\documentclass[11pt,a4paper]{article}
\usepackage[hmargin=20mm,vmargin=20mm]{geometry}
\usepackage{amsmath,amssymb,bm,mathtools,booktabs,longtable,array,graphicx,caption}
\usepackage[hidelinks]{hyperref}
\allowdisplaybreaks[2]

\hypersetup{pdftitle={Light Deflection and Kerr Frame Dragging from a Chiral Description of Spinning Sources}}

\begin{document}

\title{\vspace{-16pt}Light Deflection and Kerr Frame Dragging\\from a Chiral Description of Spinning Sources}
\author{Bai-cheng Zhang\thanks{\href{mailto:baichengzhang65@gmail.com}{\nolinkurl{baichengzhang65@gmail.com}}}
  \enspace\&\enspace Ding-fang Zeng\thanks{\href{mailto:dfzeng@bjut.edu.cn}{\nolinkurl{dfzeng@bjut.edu.cn}}, corresponding author}\\[4pt]
  {\normalsize\itshape School of Physics and Optoelectronic Engineering,}\\[-1pt]
  {\normalsize\itshape Beijing University of Technology, Beijing 100124, China}}
\date{\today}
\maketitle
\vspace{-15pt}

\begin{abstract}
Kerr frame dragging splits the bending angles of prograde and retrograde
light rays. How do this splitting and the mean bending angle depend on
the spin of the source? Using a chiral field in weak-field gravity,
we derive the normalized photon polarization trace of the long-range
one-loop amplitude for any fixed finite source spin, any transition
between spin projections, and any incident direction. The classical deflection
reproduces the Schwarzschild result through order \(G^2\) in the spinless
limit and the Kerr frame-dragging terms linear in spin. For unpolarized
light in the equatorial plane, we obtain the long-range quantum
corrections to both the splitting and the mean. In particular, a
two-graviton bubble term first appears at \(s=5/2\) and reduces both
bending angles equally. For inclined rays we separate the lateral
phase gradient from the additional classical deflection at fixed
incoming momentum and impact vector. The latter survives for a beam
parallel to the spin axis.
\end{abstract}

\linespread{0.96}\selectfont
\setlength{\jot}{2.5pt}
\setlength{\footskip}{26pt}

\setlength{\abovedisplayskip}{6pt plus 2pt minus 3pt}
\setlength{\belowdisplayskip}{6pt plus 2pt minus 3pt}
\setlength{\abovedisplayshortskip}{0pt plus 3pt}
\setlength{\belowdisplayshortskip}{5pt plus 2pt minus 2pt}
\setlength{\textfloatsep}{13pt plus 3pt minus 3pt}
\setlength{\intextsep}{10pt plus 2pt minus 2pt}

\section{Introduction}

Light passing a body of mass $m$ at impact parameter $b$ is deflected
through an angle $4Gm/(bc^2)$ at leading order in the weak-field
expansion. If the body rotates, the deflection also depends on the ray's
inclination relative to the equatorial plane and, for equatorial rays,
on whether the light travels with or against the rotation. For an
equatorial ray in the Kerr geometry, reversing the angular momentum of
the black hole at fixed incident direction and impact parameter
interchanges prograde and retrograde scattering. For an inclined ray the
deflection can also have a component normal to the plane spanned by the
incident momentum and the impact vector. Both effects can be studied
classically using Kerr null geodesics~\cite{KerrGeodesic,SerenoDeLuca}.

On horizon scales, the Event Horizon Telescope has resolved bright
emission rings around M87* and
Sagittarius~A*~\cite{EHTM87,EHTSgrA,EHTM87Epochs,EHTM872026}. In Kerr
lensing theory, strongly bent rays produce a sequence of higher-order
images of the emitting material~\cite{GrallaLupsasca}. Here we consider
rays passing at much larger impact parameters, \(b\gg Gm/c^2\), and
approach the weak-field problem through the gravitational scattering of
a photon by a massive particle. Our aim is to determine how the
deflection depends on the source spin and the inclination of the
incident ray, and to extract the long-range quantum corrections to
classical frame dragging.

Gravitational effective field theory relates light deflection at large
distances to the nonanalytic terms of the scattering amplitude at small
momentum transfer~\cite{DonoghueEFT}. Single-graviton exchange gives the
leading deflection. At one loop, the amplitude contains terms such as
$1/\sqrt{-t}$ and $\ln(-t/m^2)$, where $t$ is the squared four-momentum
transfer. These nonanalytic terms survive the transverse Fourier
transform at nonzero impact parameter and give rise to both the
next-order classical deflection and long-range quantum corrections.

For photon scattering from a heavy scalar, Bjerrum-Bohr et al.\ constructed
the cuts of the one-loop amplitude from on-shell tree amplitudes and
extracted the leading quantum correction to light
bending~\cite{Bending2015,LightLike}. Bai and Huang evaluated the
contributions from different massless intermediate
states~\cite{BaiHuang}. Ma and Zeng started from Feynman diagrams, used
integration-by-parts reduction to express them in terms of a small set
of scalar master integrals, and extracted the deflection angle from the
resulting small-angle amplitude~\cite{MaZeng}.

Extending this calculation to a rotating source requires keeping track
of its initial and final spin states. The amplitude carries source spin
indices, and averaging over the source spin at the outset would erase
the distinction between prograde and retrograde scattering.

Bastianelli et al.\ used worldline quantum field
theory to calculate the leading deflection through quadratic order in
spin~\cite{WorldlineLight}. Bautista et al.\ matched the eikonal phase
to Kerr null geodesics and obtained the scattering angles for polar
and equatorial incidence~\cite{BautistaKerr}. The phase also determines
how the photon polarization rotates~\cite{Chen2022}. Kim used the
phase difference between opposite photon helicities to calculate a
quantum correction to gravitational Faraday rotation~\cite{Kim}.
Jeong, Kim and Lee calculated both transverse components of the change
in photon momentum through order \(G^2\), keeping terms linear in the
angular momentum of a classical source~\cite{JKL}.

Here we study how the direction of propagation of unpolarized light
depends on the spin state of the source. If the source remains in its
initial state, we extract the radial and lateral deflections from the
elastic phase. For the classical terms linear in spin, we also relate
the phase gradient to the change in momentum for a specified incoming
ray. If the spin projection changes, we calculate the mean outgoing
direction of the photon conditional on the final state of the source.

To treat different spins within a common framework, we describe the
heavy source by a four-dimensional chiral field with $2s$ totally
symmetric spinor indices~\cite{Chiral2022,Delplanque2024}. At fixed
mass, the free propagator has the same scalar denominator for every
spin, and its numerator is proportional to the identity in spin space.
We can therefore use the same scalar loop integrals as $s$ varies, with
the spin dependence entering through contractions of the interaction
vertices with the external states.
We adopt the interactions linear
in curvature proposed by Cangemi et al.~\cite{Kerr2023} to reproduce
the Kerr multipoles in the three-point amplitude. These multipoles
also appear in the exponential form of the amplitude at large
spin~\cite{KerrElementary}. At four points, Bjerrum-Bohr, Chen and
Skowronek used Kerr data to constrain the contact terms in the
gravitational Compton amplitude for classical spin~\cite{BjerrumChenSkowronek}.
In our finite-spin model we retain the two-graviton contact vertices
generated by the same action that fixes the three-point coupling.

Section~\ref{sec:model} introduces the action and the external spin
states. In Sec.~\ref{sec:loop} we derive the long-range one-loop
amplitude for an arbitrary transition \(m_i\to m_f\) at fixed spin \(s\)
and extend the result to arbitrary incidence. We check the sum of the
diagrams against the two-graviton and two-photon cuts for
\(s=0,\tfrac12,\ldots,10\). Section~\ref{sec:diagramresults} relates
the elastic phase to the radial and lateral deflections.
Section~\ref{sec:applications} presents numerical results for elastic
scattering and spin transitions, followed by a comparison with Kerr
geodesics for sources of astrophysical mass.

\section{The chiral source on a flat background}\label{sec:model}

For a neutral source of fixed mass \(m\) and spin \(s\), we consider
all transitions between spin projections in the scattering process
\begin{equation}
 \gamma(k,\varepsilon_i)+\Phi_s(p,m_i)\longrightarrow
 \gamma(k',\varepsilon_o)+\Phi_s(p',m_f),\qquad
 q=k-k'=p'-p,\quad t=q^2<0.
\end{equation}
The external photons and source are on shell, with $k^2=k'^2=0$ and
$p^2=p'^2=m^2$. We parametrize the momentum transfer and incident
energy by $Q=\sqrt{-t}/m$ and $w=p\cdot k/m^2$, respectively.
In the initial rest frame of the source, the photon energy is $mw$.
We use $c=\hbar=1$, $\eta_{\mu\nu}=\operatorname{diag}(1,-1,-1,-1)$,
$g_{\mu\nu}=\eta_{\mu\nu}+\kappa h_{\mu\nu}$ and $\kappa^2=32\pi G$.
External states have relativistic normalization
$2E(2\pi)^3\delta^3(\mathbf p'-\mathbf p)$ times Kronecker deltas
for discrete quantum numbers.

\subsection{Action and spin representation}

Let $g_{\rm det}=\det(g_{\mu\nu})$. The vierbein $e^a{}_\mu$ converts
spacetime indices $\mu$ to local Lorentz indices $a$ and satisfies
$g_{\mu\nu}=e^a{}_\mu e^b{}_\nu\eta_{ab}$.
For the torsion-free metric connection $\Gamma^\rho_{\mu\nu}$, we
define the curvature by
\begin{equation}
 R^\rho{}_{\sigma\mu\nu}=\partial_\mu\Gamma^\rho_{\nu\sigma}
 -\partial_\nu\Gamma^\rho_{\mu\sigma}
 +\Gamma^\rho_{\mu\lambda}\Gamma^\lambda_{\nu\sigma}
 -\Gamma^\rho_{\nu\lambda}\Gamma^\lambda_{\mu\sigma},
 \qquad R=g^{\sigma\nu}R^\rho{}_{\sigma\rho\nu}.
\end{equation}
The gravitational and electromagnetic parts of the action are
\begin{equation}
 S_{g,\gamma}=\int d^4x\,\sqrt{-g_{\rm det}}
 \left[-\frac{2R}{\kappa^2}
 -\frac14g^{\mu\rho}g^{\nu\sigma}F_{\mu\nu}F_{\rho\sigma}\right],
 \qquad F_{\mu\nu}=\partial_\mu A_\nu-\partial_\nu A_\mu .
 \label{eq:gravity-maxwell-action}
\end{equation}
The photon and the neutral source couple to the same metric fluctuation.
At tree level they exchange a single graviton.

With \(n=2s\), we represent the source by a totally symmetric
left-handed spinor \(\Phi_{\alpha_1\ldots\alpha_n}\). Each of the
\(n\) indices takes two values, so symmetry leaves \(n+1\) independent
components. We collect them in \(|\Phi\rangle\) and form the dual
$\langle\Phi|$ by raising all indices with the antisymmetric spinor metric.
Let $\sigma^a=(1,\boldsymbol\sigma)$ and $\bar\sigma^a=(1,-\boldsymbol\sigma)$,
where $\boldsymbol\sigma$ denotes the Pauli matrices. The Lorentz
generators and the covariant derivative in this representation are
\begin{equation}\label{eq:spin-generators}
 j^{ab}=\tfrac14(\sigma^a\bar\sigma^b-\sigma^b\bar\sigma^a),\qquad
 J_s^{ab}=\Big(\sum_{i=1}^{n}j^{ab}_{(i)}\Big)\Big|_{\mathrm{Sym}^n},
 \qquad \nabla_\mu\Phi=\big(\partial_\mu+\tfrac12\omega_{\mu ab}J_s^{ab}\big)\Phi .
\end{equation}
Here \(j_{(i)}\) acts on index \(i\), and \(\omega_{\mu ab}\) is the
torsion-free spin connection. For spatial indices,
\(J_s^{ij}=-i\epsilon^{ijk}S_k\), where \(\epsilon^{123}=1\) and
\(\mathbf S\) denotes the spin-\(s\) generators~\cite{Chiral2022,Delplanque2024}.
When a covariant derivative acts on a spacetime tensor index, it also
includes the Christoffel connection for that index.

The covariant kinetic term couples the source minimally to gravity.
To reproduce the Kerr spin multipoles in the three-point amplitude,
we include additional terms linear in the curvature. In each term,
the curvature acts on two spinor indices through
\(R_-=R_{abcd}j^{ab}\otimes j^{cd}\), where \(R_{abcd}\) is the full
Riemann tensor in the local frame. A further spinor index can carry
the derivative pair
\begin{equation}
 D_\alpha{}^\beta=\overleftarrow{\nabla}_{\alpha\dot\gamma}
      \overrightarrow{\nabla}^{\dot\gamma\beta},\qquad
 \nabla_{\alpha\dot\gamma}=\sigma^a_{\alpha\dot\gamma}e_a{}^\mu\nabla_\mu,\qquad
 \nabla^{\dot\gamma\beta}=\bar\sigma^{a\dot\gamma\beta}e_a{}^\mu\nabla_\mu .
\end{equation}
Dotted indices transform in the right-handed spinor representation.
The left and right arrows indicate derivatives acting on the outgoing
and incoming fields, respectively. We denote the identity on one
spinor index by $I_2$. Following Eqs.~(5)--(7) of Ref.~\cite{Kerr2023},
we take the source action through first order in curvature to be
\begin{align}
 S_{\Phi}=\int d^4x\sqrt{-g_{\rm det}}\,\bigg\{&
 \tfrac12 g^{\mu\nu}\langle\nabla_\mu\Phi|\nabla_\nu\Phi\rangle
 -\tfrac12m^2\langle\Phi|\Phi\rangle \nonumber\\[-2pt]
 &-\tfrac14\sum_{d=0}^{n-2}\frac{n-d-1}{m^{2d}}
 \langle\Phi| D^{\odot d}\odot R_-\odot I_2^{\odot(n-d-2)}|\Phi\rangle\bigg\}.
 \label{eq:source-action}
\end{align}
The components of $\Phi$ commute for integer spin and are Grassmann odd
for half-integer spin. The invariant spinor pairing
is symmetric for even $n$ and antisymmetric for odd $n$.
The product $\odot$ assigns the factors to distinct spinor indices
and projects both the input and the output onto the totally symmetric
subspace. For example, on a symmetric two-index state, $A\odot B$
acts as $(A\otimes B+B\otimes A)/2$. Each term in the sum assigns
\(d\) indices to derivative pairs and two more to \(R_-\), so the sum
is empty for \(n<2\). We retain the derivative ordering of Eq.~(5)
of Ref.~\cite{Kerr2023}.

The three-point amplitude alone does not determine the independent
four-point contact terms~\cite{AoudeContacts}. For example,
Ben-Shahar et al.\ matched curvature-squared worldline operators to
a proposed classical Kerr Compton amplitude~\cite{BenShaharWorldline}.
In our finite-spin model we set the coefficients of independent
operators quadratic or higher in the curvature to zero. We retain all
two-graviton contact terms generated by Eq.~\eqref{eq:source-action}.

We use a generating polynomial to select a spin transition without
enumerating spin configurations. In the laboratory we quantize spin
along \(Z\), normal to the equatorial plane \(XY\). Let \(|a\rangle\)
be the normalized symmetric product of \(a\) down spins and \(n-a\)
up spins. Its spin projection is \(s-a\), so the outgoing and incoming
states contain \(a_f=s-m_f\) and \(a_i=s-m_i\) down spins, respectively.
The variables \(y\) and \(x\) count these spins. For a matrix acting
on one spinor index in the basis \((\uparrow,\downarrow)\), we define
\begin{equation}
 f_M(y,x)=
 \begin{pmatrix}1&y\end{pmatrix}M\begin{pmatrix}1\\x\end{pmatrix}
 =M_{00}+M_{01}x+M_{10}y+M_{11}yx .
 \label{eq:spin-factor-polynomial}
\end{equation}
From the product of \(n\) such polynomials we obtain the matrix element
\begin{equation}
 \langle a_f|M_1\odot\cdots\odot M_n|a_i\rangle
   =\frac{[y^{a_f}x^{a_i}]\prod_{j=1}^n f_{M_j}(y,x)}
           {\sqrt{\binom n{a_f}\binom n{a_i}}} .
 \label{eq:spin-project}
\end{equation}
Here \([y^{a_f}x^{a_i}]\) extracts the coefficient that sums all
configurations with the required outgoing and incoming projections.
The denominator normalizes both states. Setting all \(M_j=I_2\)
gives \((1+yx)^n\) and recovers the identity matrix \(\delta_{a_fa_i}\).

For \(n\ge1\), the generator in Eq.~\eqref{eq:spin-generators} is
\(J_s^{ab}=n\,j^{ab}\odot I_2^{\odot(n-1)}\), since \(\odot\) averages
over the \(n\) positions of \(j^{ab}\).
As an example, consider \(J_1^{31}\) in the \(S_z\) basis. Since
\(j^{31}=-i\sigma_y/2\), its one-index polynomial is
\(f_{j^{31}}=(y-x)/2\). The spin-one transition \(0\to+1\)
corresponds to \(a_i=1\) and \(a_f=0\).
Equation~\eqref{eq:spin-project} then gives
\begin{equation}
 \langle 1,+1|J_1^{31}|1,0\rangle
 =\frac{[y^0x^1]\,2f_{j^{31}}f_{I_2}}{\sqrt{2}}
 =\frac{[y^0x^1]\,(y-x)(1+yx)}{\sqrt{2}}
 =-\frac{1}{\sqrt{2}} .
\end{equation}

\subsection{External states, propagators, and gauge fixing}

We use the Fourier kernel $e^{-il\cdot x}$ for the fields $h,A,\Phi$.
The incoming photon and source waves are $\varepsilon_i e^{-ikx}$ and
$u_i e^{-ipx}$, and the corresponding outgoing waves are
$\varepsilon_o^*e^{ik'x}$ and $\widetilde u_o e^{ip'x}$.
The photon polarizations obey $\varepsilon_i\cdot k=\varepsilon_o\cdot k'=0$.
Starting from a rest-frame spin state \(\xi_m\), we construct the source
wave functions using the normalized left-handed boost
\begin{equation}
 B(p)=\frac{(p^0+m)I_2-\mathbf p\cdot\boldsymbol\sigma}
                 {\sqrt{2m(p^0+m)}},\quad U_s(p)=\mathrm{Sym}^n B(p),\quad
 u_i=U_s(p)\xi_{m_i},\qquad \widetilde u_o=\xi_{m_f}^\dagger U_s(p')^{-1}.
\end{equation}
Since the boost acts on each index separately, we evaluate a vertex
between moving states by replacing each factor \(M_j\) in
Eq.~\eqref{eq:spin-project} by \(B(p')^{-1}M_jB(p)\).
Appendix~\ref{app:spin-derivation} derives the outgoing row vector
from the invariant spinor pairing.

We evaluate the diagrams in linear harmonic gauge for gravity and
Feynman gauge for electromagnetism. With
$f_\mu=\partial^\nu h_{\mu\nu}-\partial_\mu h/2$ and
$h=\eta^{\mu\nu}h_{\mu\nu}$, the gauge-fixing density is
$f_\mu f^\mu-(\partial_\mu A^\mu)^2/2$.
The gravitational ghost and antighost $c^\mu,\bar c_\mu$ are anticommuting
vectors. Their action is $S_{\rm gh}=-\int d^4x\,\bar c^\mu f_\mu(\delta_c h)$, with
\begin{align}
 \delta_c h_{\mu\nu}
 =\partial_\mu c_\nu+\partial_\nu c_\mu+
 \kappa\big(c^\rho\partial_\rho h_{\mu\nu}
            +h_{\rho\nu}\partial_\mu c^\rho+h_{\mu\rho}\partial_\nu c^\rho\big).
\end{align}
The flat-space Lorenz condition makes the Abelian determinant
field independent.
We denote symmetric graviton index pairs by $I=(\mu\nu)$ and
$J=(\rho\sigma)$. For internal momentum $l$, the propagators with
four-dimensional numerators are
\begin{subequations}\label{eq:prop-open}
\begin{align}
 D^h_{IJ}(l)&=\frac{iP_{\mu\nu,\rho\sigma}}{l^2+i0},&
 P_{\mu\nu,\rho\sigma}
 &=\tfrac12(\eta_{\mu\rho}\eta_{\nu\sigma}+
             \eta_{\mu\sigma}\eta_{\nu\rho}-\eta_{\mu\nu}\eta_{\rho\sigma}),\\
 D^A_{\alpha\beta}(l)&=\frac{-i\eta_{\alpha\beta}}{l^2+i0},&
 [D_s(l)]^a{}_b&=\frac{i\delta^a{}_b}{l^2-m^2+i0},\qquad
 [D_c(l)]^\mu{}_\nu=\frac{i\delta^\mu{}_\nu}{l^2+i0}.
\end{align}
\end{subequations}
The indices of \(D_s\) label spin projections. Its scalar denominator
follows from the free kinetic term in Eq.~\eqref{eq:source-action}.
We compare our scalar result with that of Ma and Zeng~\cite{MaZeng}
after summing the diagrams in each gauge, since switching to nonlinear
harmonic gauge changes both the three-graviton and the ghost vertices.

\subsection{One-graviton vertices}

\begin{figure}[htbp]\centering
\includegraphics[width=.7\linewidth,height=4.7cm,keepaspectratio]{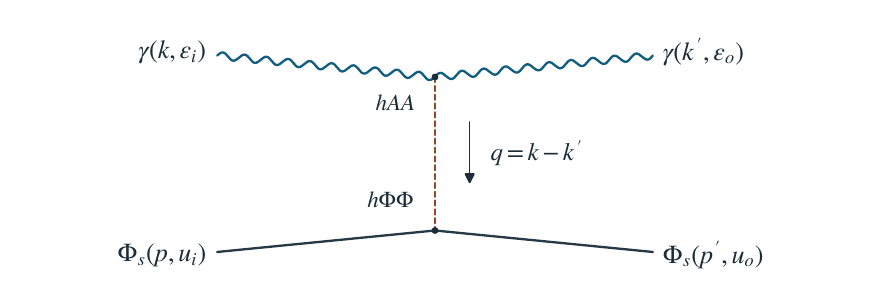}
\caption{In tree-level elastic scattering, a virtual graviton carrying
momentum $q$ couples the photon and source stress tensors.}\label{fig:tree}
\end{figure}

At each matter vertex we list the outgoing momentum first. The graviton
carries momentum \(q\) into the source vertex and \(-q\) into the
photon vertex. We include the Feynman factor \(i\) and suppress the
momentum-conserving delta function.
Varying the metric about flat space with perturbation $H_{\mu\nu}$ gives
$\delta\sqrt{-g_{\rm det}}=\kappa\operatorname{tr}(\eta^{-1}H)/2$ and
$\delta g^{\mu\nu}=-\kappa H^{\mu\nu}$. For the incoming and outgoing
photons, we define
$F_i^{\alpha\beta}=k^\alpha\varepsilon_i^\beta-k^\beta\varepsilon_i^\alpha$ and
$F_o^{*\alpha\beta}=k'^\alpha\varepsilon_o^{*\beta}-k'^\beta\varepsilon_o^{*\alpha}$.
Contracting the Maxwell vertex with both photon polarizations gives
\begin{align}
 \varepsilon_o^* V_\gamma^{\mu\nu}(k',k)\varepsilon_i
 &=-\tfrac{i\kappa}{2}\,T_\gamma^{\mu\nu},\\
 T_\gamma^{\mu\nu}
 &=-F_o^{*\mu\lambda}F_i^\nu{}_\lambda-F_i^{\mu\lambda}F_o^{*\nu}{}_\lambda
        +\tfrac12\eta^{\mu\nu}F_o^{*\alpha\beta}F_{i,\alpha\beta}.
\end{align}
Choosing basis vectors for both polarizations gives the tensor
$V_\gamma^{\mu\nu;\beta\alpha}$ with outgoing and incoming photon
indices $\beta,\alpha$, respectively.
For outgoing and incoming source momenta $u,v$, we define
\begin{align}
 K^{\mu\nu}&=u^\mu v^\nu+u^\nu v^\mu-\eta^{\mu\nu}(u\cdot v-m^2),&
 D_{uv}&=(u_a\sigma^a)(v_b\bar\sigma^b)/m^2,\label{eq:derivative-pair}\\
 Z_{1/2}^\mu&=(u-v)_a j^{a\mu},&
 Z_s^\mu&=(u-v)_a J_s^{a\mu}.
\end{align}
With the convention $A^{(\mu}B^{\nu)}=(A^\mu B^\nu+A^\nu B^\mu)/2$,
the source vertex for a single graviton is
\begin{align}
 V_s^{\mu\nu}(u,v)&=-\tfrac{i\kappa}{2}
 \bigg[K^{\mu\nu}I_{n+1}+(u+v)^{(\mu} Z_s^{\nu)}
 +2\sum_{d=0}^{n-2}(n-d-1)Z_{1/2}^\mu\odot Z_{1/2}^\nu\odot D_{uv}^{\odot d}
                                      \odot I_2^{\odot(n-d-2)}\bigg].\label{eq:vs}
\end{align}
The bracketed expression is the source stress tensor \(T_s^{\mu\nu}\).
Its three terms arise from the explicit metric dependence of the kinetic
and mass terms, the spin connection, and the curvature insertion,
respectively. The connection acts through the total generator \(J_s\),
while the curvature acts through \(j\) on two distinct indices.
On plane waves each derivative pair \(D/m^2\) reduces to \(D_{uv}\).
Connecting the two
vertices by a graviton propagator as in Fig.~\ref{fig:tree} gives
\begin{equation}
 i\mathcal M^{(0)}=(\widetilde u_o V_s^{I}(p',p)u_i)
     D^h_{IJ}(q)\,(\varepsilon_o^*V_\gamma^{J}(k',k)\varepsilon_i).
 \label{eq:tree-sewn}
\end{equation}
In the forward limit for a scalar source and unchanged photon polarization,
$T_s^{\mu\nu}\to2p^\mu p^\nu$ and $T_\gamma^{\rho\sigma}\to2k^\rho k^\sigma$.
The pole residue $\lim_{t\to0^-}t\mathcal M^{(0)}=-\kappa^2(p\cdot k)^2$
checks the sign of the propagator and the normalization of both vertices.

\section{The one-loop amplitude for a spinning source}
\label{sec:loop}

\begin{figure}[htbp]\centering
\includegraphics[width=.88\linewidth,height=.59\textheight,keepaspectratio]{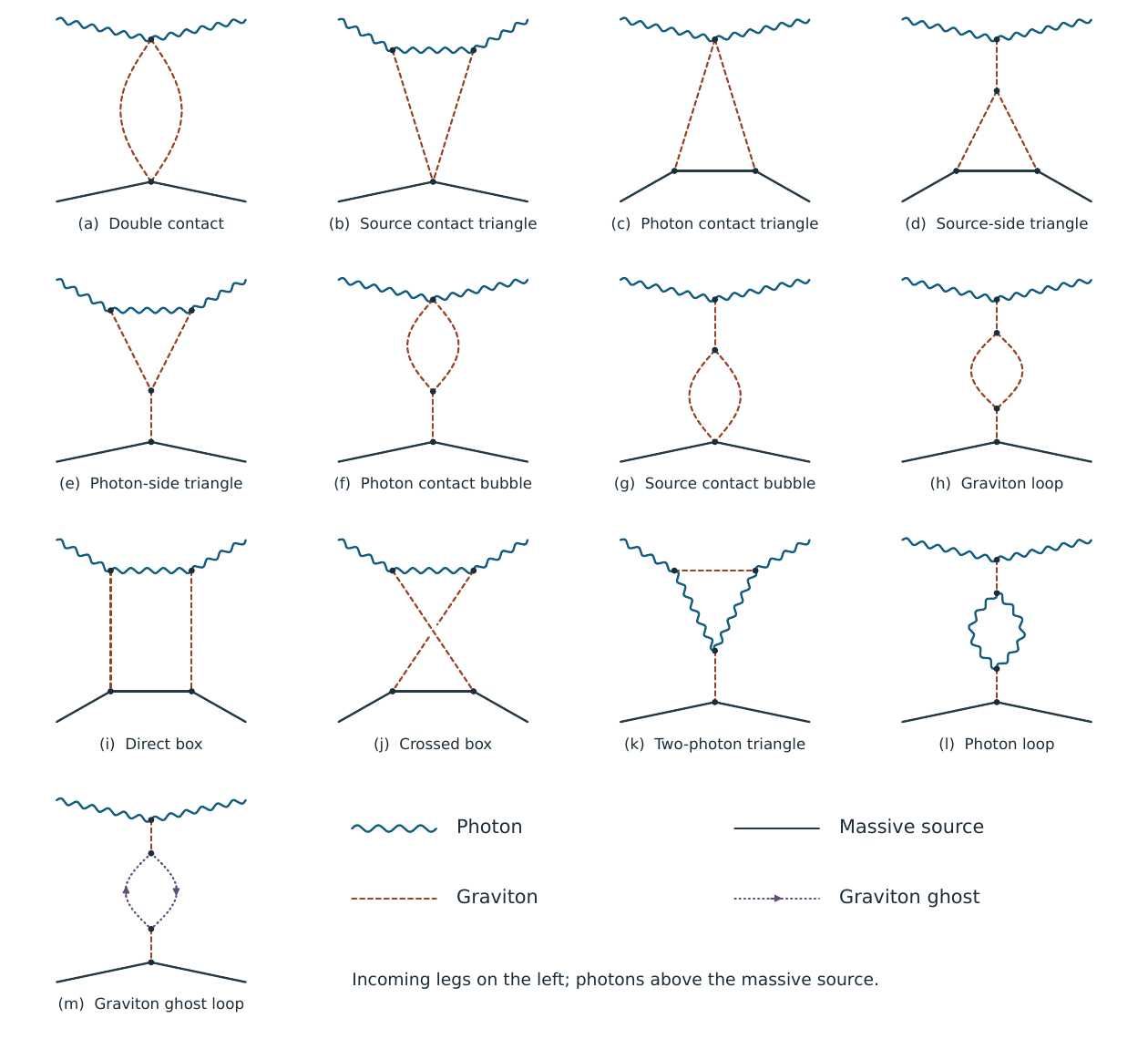}
\caption{One-loop diagrams (a)--(m) for photon scattering from a source
of spin $s$, labeled as in Ref.~\cite{MaZeng}. In the crossed box (j)
the exchanged gravitons cross without interacting. The self-energy
loops in (h), (l), and (m) contain gravitons, photons, and gravitational
ghosts, respectively.}
\label{fig:allloops}
\end{figure}

For impact parameters \(b>0\) we need only the terms nonanalytic in
the momentum transfer. The Fourier transform of a polynomial in the
components of \(\mathbf q_\perp\) has support only at \(b=0\).
We expand each diagram in Fig.~\ref{fig:allloops} at small momentum
transfer and fixed \(w>0\), with \(\bar\mu=m\), \(L=\ln Q^2\), and
\(g=Gm^2\). We contract numerator tensors in four dimensions and
evaluate the loop integrals in \(D=4-2\epsilon\) dimensions.
We organize the nonanalytic dependence on momentum transfer through
order \(Q^2\) as
\begin{equation}
 \left.i\mathcal M_{(j)}^{(1)}\right|_{\rm transfer}
 =i g^2\sum_{d=-2}^{2}Q^d
 \left[B_{jd}L+C_{jd}L^2+P_{jd}\frac{L}{\epsilon_{\rm IR}}+H_{jd}\right].
 \label{spin3-branches}
\end{equation}
Each coefficient is a matrix with rows \((m_f,\lambda_o)\) for the
final states and columns \((m_i,\lambda_i)\) for the initial states.
At each power \(d\), \(B_{jd}\) and \(C_{jd}\) multiply the finite
single and double logarithms, while \(P_{jd}\) multiplies the
logarithmic infrared pole. We identify the square-root branch
\(H_{jd}\) in the scalar integrals. A numerator factor \(Q\) can cancel a
\(1/Q\) singularity, leaving a contribution to \(H_{j0}\) that still
depends on the direction of the momentum transfer.

\subsection{The thirteen one-loop diagrams}
\label{sew3-integrands}

In the direct box (i), the gravitons carry momenta \(\ell\) and
\(r=q-\ell\). With the vertices of
Sec.~\ref{sec:model} and the propagators in Eq.~\eqref{eq:prop-open},
the source and photon lines contribute the respective tensors
\begin{equation}
\begin{aligned}
 \mathcal S^{IJ}(\ell,r)&=\widetilde u_o V_s^J(p',p+\ell)
             D_s(p+\ell)V_s^I(p+\ell,p)u_i,\\
 \mathcal P^{KL}(\ell,r)&=\varepsilon_o^* V_\gamma^L(k',k-\ell)
             D^A(k-\ell)V_\gamma^K(k-\ell,k)\varepsilon_i .
\end{aligned}
\end{equation}
Connecting the two lines with graviton propagators gives
\begin{equation}
 i\mathcal M_{(i)}^{(1)}=\mu^{2\epsilon}
 \int\frac{d^D\ell}{(2\pi)^D}\,
 \mathcal S^{IJ}(\ell,r) D^h_{IK}(\ell)D^h_{JL}(r)
 \mathcal P^{KL}(\ell,r).
 \label{eq:direct-box}
\end{equation}
In the crossed box (j) we reverse the order on the photon line,
replacing \(\mathcal P^{KL}(\ell,r)\) with
\(\mathcal P^{LK}(r,\ell)\) and leaving the source line unchanged.

In (a)--(h), the two gravitons can also attach at either end to a
single contact vertex or to a three-graviton vertex. To obtain a
contact vertex, we set \(h=z_1H_1+z_2H_2\) in the action and extract
the coefficient of \(z_1z_2\), including the variations of the
vierbein and connection. Diagrams (a), (f), (g), and (h) have two
interchangeable graviton lines and hence a symmetry factor of \(1/2\).
In (k) an internal graviton joins two photon lines. The photon loop
(l) carries a factor of \(1/2\), and the closed ghost loop (m)
supplies a minus sign.

In six diagrams a single graviton carries the fixed momentum transfer
\(q\) from the loop to the source. In the other seven, the source
vertices depend on \(\ell\) and must be integrated with the photon tensor.

\subsection{Six diagrams without loop-dependent source vertices}
\label{spin3-six}

In (e), (f), (h), and (k)--(m), the source current
\(\widetilde u_o V_s^I(p',p)u_i\) factors out of the loop integral.
We reduce the remaining tensor integrals to a massless bubble \(J_2\)
and a massless triangle \(J_{3,0}\) with two lightlike legs~\cite{EZ}.
For real inverse propagators \(d_a\), our convention for the scalar
integrals gives
\begin{equation}
 J_N=\frac{\mu^{2\epsilon}}{i}\int\frac{d^D\ell}{(2\pi)^D}
      \prod_{a=1}^N\frac{1}{d_a+i0},\quad
 16\pi^2J_2\big|_L=-L,\quad
 16\pi^2tJ_{3,0}\big|_{\log}=-\frac{L}{\epsilon_{\rm IR}}+\frac{L^2}{2}.
 \label{spin3-four-masters}
\end{equation}
The photon vertex corrections (e) and (f) contain a tensor independent
of the tree-level photon tensor. It enters with opposite signs and
cancels in their sum.

Writing \(\mathcal M_B=\mathcal M^{(0)}\) for the tree amplitude in
Eq.~\eqref{eq:tree-sewn}, we find that the six diagrams sum to
\begin{equation}
 \left.\frac{\mathcal M_{\rm six}^{(1)}}{g^2}\right|_{\rm transfer}
 =\frac{\kappa^2 t\,\mathcal M_B}{16\pi^2g^2}
 \left(\frac{97}{120}L-\frac18 L^2+\frac14\frac{L}{\epsilon_{\rm IR}}\right).
 \label{spin3-six-coeffs}
\end{equation}
The contributions of (e)+(f), (h), (k), (l), and (m) to \(97/120\)
are \(-13/48\), \(71/120\), \(25/48\), \(1/20\), and \(-1/12\),
respectively.
Only the triangle (k) generates \(L^2\) and \(L/\epsilon_{\rm IR}\).
At each order \(d\), multiplying the coefficient of \(Q^d\) in the
prefactor by \(97/120,-1/8,1/4\) gives the contributions to
\(B_d,C_d,P_d\), respectively.

\subsection{Seven diagrams with loop-dependent source vertices}
\label{x3-extract}

For (a)--(d), (g), (i), and (j), we measure momenta in units of \(m\).
The matrix numerator \(N_j(\ell)\) includes the external states,
symmetry factor, and any fixed propagator, with \(\kappa^4\) factored
out. Combining the \(N\) loop denominators with Feynman parameters
\(x_a\) and completing the square gives
\(\sum_a x_a d_a=(\ell-h)^2-\Delta\).
Odd powers of \(\ell-h\) integrate to zero. For each even power, the
angular average contracts \(r\) pairs of indices. Radial integration gives
\begin{equation}
 I_j=\frac{(-1)^N}{r_\Gamma}\int[dX]\sum_{r\ge0}
 \frac{\Gamma(\nu)}{(\Delta-i0)^\nu}
 \frac{(-\Box_h)^r N_j(h)}{4^r r!},\qquad
 \nu=N-2+\epsilon-r,\qquad
 \mathcal M_{(j)}^{(1)}=64g^2 I_j .
 \label{x3-gauss}
\end{equation}
Here \([dX]=\delta(1-\sum_a x_a)\prod_a dx_a\) on \(x_a\ge0\),
\(r_\Gamma=\Gamma(1+\epsilon)\Gamma^2(1-\epsilon)/\Gamma(1-2\epsilon)\)
and \(\Box_h=\partial_{h^\mu}\partial_{h_\mu}\) acts only on the
numerator. At fixed spin, \(N_j\) is polynomial in the loop momentum,
so the sum terminates.
For the massive triangles and boxes, we assign \(x,y,z\) to
\((p+\ell)^2-1,\ell^2,(\ell-q)^2\), respectively. In the boxes we
assign a fourth parameter \(v\) to \((\ell-k_\chi)^2\), with
\(k_\chi=k\) in (i) and \(k_\chi=-k'\) in (j). Writing
\(w_\chi=p\cdot k_\chi\), we obtain the shifts and denominators

\begin{equation}
\begin{array}{lcll}
 \text{Diagrams}&N& h&\Delta\\ \hline
 \text{Bubbles (a),(g)}&2&yq& Q^2 y(1-y)\\
 \text{Photon triangle (b)}&3&xk+yk'& Q^2xy\\
 \text{Massive triangles (c),(d)}&3&-xp+zq&x^2+Q^2yz\\
 \text{Boxes (i),(j)}&4&-xp+zq+v k_\chi&x^2-2w_\chi xv+Q^2yz
\end{array}
\label{x3-boxroute}
\end{equation}
In (b) we integrate over the internal photon momentum \(k-\ell\), so
the numerator in Eq.~\eqref{x3-gauss} becomes \(N_b(k-h)\).
The bubbles (a) and (g) have only simple poles. In (b) a double pole
would require a nonzero numerator at the common endpoint \(x=y=0\).
The internal photon momentum vanishes there, and each Maxwell vertex
supplies one power of this momentum. Thus only simple poles remain.
Since \((Q^2)^{-\epsilon}/\epsilon=1/\epsilon-L+O(\epsilon)\),
the only nonanalytic term in these three diagrams is the single
logarithm, whose coefficient is \(B_{jd}\) at order \(Q^d\).

For (c), (d), (i), and (j), we split the denominator into \(Q^2yz\)
and a remainder \(\Delta_0\). The Mellin--Barnes representation gives
\begin{equation}
 \frac{\Gamma(\nu)}{(\Delta-i0)^\nu}
 =\int_{\mathcal C}\frac{du}{2\pi i}
 \frac{\Gamma(-u)\Gamma(\nu+u)(Q^2yz)^u}
 {(\Delta_0-i0)^{\nu+u}} .
 \label{x3-box}
\end{equation}
The initial contour lies in the strip
\(-\operatorname{Re}\nu<\operatorname{Re}u<0\) separating the poles
of the two gamma functions. We continue analytically in \(\nu\).
For small \(Q\) we close the contour to the right and take residues
before expanding in \(\epsilon\). In the massive triangles the region
\(x\sim Q\), where both terms in \(\Delta\) are comparable, produces
the square-root branch beginning at \(1/Q\).

The boxes also have double poles in \(u\). Differentiating \((Q^2)^u\)
at such a pole supplies a factor of \(L\). A simultaneous pole in \(\epsilon\)
gives \((Q^2)^{-\epsilon}L/\epsilon=L/\epsilon-L^2+O(\epsilon)\).
For the direct box (i) we use \(w_\chi=w\) and
\(\ln(-2w-i0)=\ln(2w)-i\pi\). For the crossed box (j) we retain
\(w_\chi=-w+Q^2/2\) until the final expansion.

We determine the power \(d\) only after multiplying each integral by
its matrix coefficient. For example, a box term
\(Q^{-2}L\sum_{a\ge0}M_aQ^a\) in units of \(g^2\) contributes
\(M_{d+2}\) to \(B_{jd}\). Thus \(B_{j2}\) requires the expansion of
the numerator, including both external boosts, through \(Q^4\).

\subsection{Infrared poles and on-shell checks}
\label{sec:long-range-checks}

For each power \(d\) and branch \(W=B,C,P,H\) in
Eq.~\eqref{spin3-branches}, we sum the thirteen matrices in a common
spin and polarization basis, \(W_d=\sum_{j=(a)}^{(m)}W_{jd}\).
We check the infrared pole and the discontinuity in the momentum
transfer before averaging over photon polarizations or subtracting
the elastic iteration.

\paragraph{Soft pole.}
We expand the tree amplitude as
\(\mathcal M_B/(32\pi g)=\sum_{d\ge-2}Q^d T_d\), setting \(T_d=0\)
for \(d<-2\). The double pole cancels when we sum the soft-graviton
exchanges between the six pairs of external legs and include the
residues of the two massive legs~\cite{WeinbergSoft}. The remaining
single pole is
\begin{align}
 \left.\frac{\mathcal M^{(1)}}{g^2}\right|_{\rm soft\ pole}
 &=\frac{1}{\epsilon_{\rm IR}}\sum_{d=-2}^{2}Q^d(S_d+P_dL),
 \qquad P_d=-16T_{d-2},\label{spin3-soft-pole}\\
 S_d&=32\left[-2i\pi w T_d+
 \left(\ln(2w)+\frac1{12}\right)T_{d-2}
 -\left(\frac1{4w}+\frac1{10}\right)T_{d-4}\right].
 \label{spin3-soft-sum}
\end{align}
This calculation checks the coefficient \(P_d\) of the
logarithmic pole already included in Eq.~\eqref{spin3-branches}.
To recover the full virtual soft pole, we add \(S_d/\epsilon_{\rm IR}\)
at each order \(d\).

\paragraph{Two-particle cuts.}
We compare the covariant diagram sum with the two-graviton and
two-photon cuts. The crossed initial and final states are
\(I_t=\gamma(k)\gamma(-k')\) and \(F_t=\Phi_s(p')\bar\Phi_s(-p)\).
Both cut momenta flow from the photon tree to the source tree, with
\(l_1+l_2=q\) and \(l_1^2=l_2^2=0\). Defining
\(\operatorname{Disc}_t F=F(t+i0)-F(t-i0)\), we sew the on-shell
tree amplitudes, including their contact terms, to obtain
\begin{equation}
 \left.\frac{\operatorname{Disc}_t\mathcal M^{(1)}_{I_t\to F_t}}{i}
 \right|_{hh,\,\gamma\gamma}
 =
 \sum_{Y=hh,\,\gamma\gamma}\frac{1}{2!}
 \int d\Pi_2(q;l_1,l_2)
 \sum_{\lambda_1,\lambda_2}
 \mathcal T^{(0)}_{Y_\lambda\to F_t}\,
 \mathcal T^{(0)}_{I_t\to Y_\lambda}.
 \label{eq:doublecut}
\end{equation}
Here \(d\Pi_2\) is the two-body phase-space measure, and \(1/2!\)
accounts for identical particles. We sum over physical helicities
using outgoing polarizations on the photon tree and their duals on
the source tree. For real momenta in the physical region, the source
tree equals \((\mathcal T^{(0)}_{F_t\to Y_\lambda})^*\) when Hermitian
conjugation relates the two processes. Below the source-pair threshold
we analytically continue the product without conjugating the continued
momenta.

The two-photon cut gives the sum of diagrams (k) and (l),
\begin{equation}
 (B_d,C_d,P_d,H_d)_{\gamma\gamma}=(-548/15,8,-16,0)T_{d-2}.
\end{equation}
The two-graviton cut accounts for the
other eleven diagrams, including the ghost loop (m). We reconstruct
the box and triangle coefficients from the poles of the cut integrand,
using the analytic bubble coefficients and the soft relation
\(P_d=-16T_{d-2}\) as inputs. We omit \(S_d\) from both sides.

At \(w=0.01\), we compare the coefficient matrices \(B_d\), \(C_d\),
\(P_d\), and \(H_d\) obtained from the diagrams with those reconstructed
from the cuts for \(d=-2,\ldots,2\) and \(s=0,\tfrac12,\ldots,10\).
Each row below covers
\(20\sum_{n=0}^{20}[2(n+1)]^2=264\,880\) complex entries, including
both polarizations of each photon. With
\(\|M\|_{\max}=\max_{ab}|M_{ab}|\), we define the absolute and scaled
discrepancies for each matrix by
\begin{equation}
 e_{\rm abs}=\|W_d^{\rm cov}-W_d^{\rm cut}\|_{\max},
 \qquad
 e_{\rm sc}=\frac{e_{\rm abs}}{\max(1,\|W_d^{\rm cut}\|_{\max})}.
\end{equation}
The maxima over powers, branches, and spins are
\[
\begin{array}{lcc}
 \toprule
 \text{Intermediate states} & \max e_{\rm abs} & \max e_{\rm sc}\\
 \midrule
 hh              & 5.54\times10^{-8}  & 2.89\times10^{-10}\\
 \gamma\gamma    & 7.65\times10^{-14} & 8.83\times10^{-15}\\
 hh+\gamma\gamma & 5.54\times10^{-8}  & 2.90\times10^{-10}\\
 \bottomrule
\end{array}
\]

\subsection{Spin transitions with the quantization axis along the momentum transfer}
\label{spin3-sums}

The amplitude in Sec.~\ref{sec:long-range-checks} still carries both
photon polarization and source spin indices. We now take the
normalized trace over the photon polarizations while keeping the
initial and final spin projections \(m_i\) and \(m_f\) of the source fixed.

We first quantize the source spin along the momentum transfer
\(\boldsymbol q\). In the Breit frame, we choose the positive \(z\)
axis along \(\boldsymbol q\) and the positive \(x\) axis along
\(\boldsymbol k+\boldsymbol k'\), which bisects the angle between
the incoming and outgoing photon momenta.

To take the trace over photon polarizations, we must fix the relative
phases of the incoming and outgoing helicity states. For a photon
propagating along \(\hat{\boldsymbol n}\), we use
\begin{equation}
 \boldsymbol\varepsilon_\lambda(\hat{\boldsymbol n})
 =\frac{\hat{\boldsymbol y}\times\hat{\boldsymbol n}
        +i\lambda\hat{\boldsymbol y}}{\sqrt{2}} .
\end{equation}
For both the amplitude and its coefficients, we take the normalized
trace by averaging the two helicity-preserving matrix elements,
\begin{equation}
 \mathcal A^{(1)}_{m_fm_i}
 =\tfrac12\sum_{\lambda=\pm1}\mathcal M^{(1)}_{m_f,\lambda;\,m_i,\lambda},
 \qquad \overline W_d=\tfrac12\operatorname{tr}_\gamma W_d .
\end{equation}
Here \(W=B,C,P,H\), and each \(\overline W_d\) acts on the
\(2s+1\) spin states of the source. For any fixed \(w>0\), the
amplitude for \(m_i\to m_f\) is therefore
\begin{equation}
 \left.\frac{\mathcal A^{(1)}_{m_fm_i}}{g^2}\right|_{\rm transfer}
 =\sum_{d=-2}^{2}Q^d
 \langle s,m_f|\left(
 \overline B_dL+\overline C_dL^2
 +\overline P_d\frac{L}{\epsilon_{\rm IR}}+\overline H_d
 \right)|s,m_i\rangle .
 \label{eq:chthree-allm}
\end{equation}

In the chiral representation, each spin generator is the sum of its
actions on the \(n=2s\) symmetric spinor indices. We use
Eq.~\eqref{eq:spin-project} to group the integrated terms by the
number \(k\) of distinct indices on which the vertices and boosts act.
For \(k\le4\), we match the resulting polynomials to the 35 symmetrized
products of up to four spin generators (Appendix~\ref{app:spin-reduction}).
Let \(I\) be the identity in spin space and write \(X=S_x\) and
\(Y=-S_y\) for the spin components along the bisector and
\(\hat{\boldsymbol x}\times\hat{\boldsymbol z}\), respectively.
For \(k\le4\), only seven of the 35 operators survive the sum
over all thirteen diagrams. They are
\begin{equation}
 I,\quad Y,\quad Y^2,\quad X^2,\quad Y^3,\quad
 \operatorname{Sym}(YX^2)=\tfrac13(YX^2+XYX+X^2Y),\quad Y^4 .
\end{equation}
To see which terms with \(k\ge5\) can contribute through order \(Q^2\),
consider first the soft region of a box diagram. Each of the \(k\)
indices supplies at least one power of \(Q\), while the scalar box
integral starts at \(Q^{-2}\). A contact vertex on the source can lower
the power of \(Q\) in the numerator by one, but it also removes a source
propagator of order \(Q^{-1}\). In either case the soft contribution
starts at \(Q^{k-2}\) or higher and hence lies beyond our expansion.

A contribution at order \(Q^2\) does survive when the loop momentum is
collinear with the photon momentum. For \(k\ge5\), the sum of these
terms from diagrams (b), (i) and (j) is regular on the two-graviton
cut, as shown in Appendix~\ref{app:bubble-derivation}. We denote the
resulting bubble contribution by \(Q^2L\,\mathcal U_n\). It enters
only \(\overline B_2\).

To display the coefficients in Eq.~\eqref{eq:chthree-allm}, we define
\begin{equation}
 \begin{gathered}
 R=\ln(2w),\qquad
 c_w=\frac{1}{8w^2}-\frac{1}{12},\qquad
 e_w=\frac{(1+2w)^2}{32w^4},\\[3pt]
 b_w=(48w-16)R+32w^2+\frac{488w+214}{15}.
 \end{gathered}
\end{equation}
The coefficients of the finite terms proportional to \(L\) are
\begin{subequations}\label{eq:chthree-B}
\begin{align}
 \overline B_{-2}&=64i\pi w^3 I,\qquad
 \overline B_{-1}=-64\pi w^3Y,\\
 \label{eq:chthree-B-zero}\overline B_0&=-w^2(96R+256/15)I-32i\pi w^3Y^2,\\
 \overline B_1&=iw^2(224/15-96R)Y-64\pi w^3(c_wY-Y^3/6),\\
 \overline B_2&=b_w I+w^2\big[(48R-232/15)Y^2+24X^2\big]+\mathcal U_n
 \nonumber\\
 &\quad+64i\pi w^3\big[e_wI-c_wY^2+Y^4/24+X^2/(8w^2)\big].
\end{align}
\end{subequations}
The coefficients of the double logarithm and the logarithmic soft pole are
\begin{equation}
 \begin{array}{c|cc}
 d&\overline C_d&\overline P_d\\ \hline
 -2,-1&0&0\\
 0&32w^2I&-16w^2I\\
 1&32iw^2Y&-16iw^2Y\\
 2&(2-16w)I-16w^2Y^2&(4+8w)I+8w^2Y^2
 \end{array}
 \label{eq:chthree-CP}
\end{equation}
The terms that originate from the square-root branch of the scalar
integrals have coefficients
\begin{subequations}\label{eq:chthree-H}
\begin{align}
 \overline H_{-2}&=0,\qquad
 \overline H_{-1}=30\pi^2w^2I,\qquad
 \overline H_0=40i\pi^2w^2Y,\\
 \overline H_1&=\pi^2\left[
   \left(\frac{105}{4}w^2-15w+\frac52\right)I
    -\frac{w^2}{4}(95Y^2-35X^2)\right],\\
 \overline H_2&=-i\pi^2\left[
  9w^2Y^3-7w^2\,\operatorname{Sym}(YX^2)
       +\left(20w-5-\frac{50}{3}w^2\right)Y\right].
\end{align}
\end{subequations}

To evaluate \(\mathcal U_n\), we use the polynomial representation of
Eq.~\eqref{eq:spin-project}. The identity on one spinor index gives
\(A=f_{I_2}=1+yx\), and the Pauli matrix along the beam bisector gives
\(f_{\sigma_x}=x+y\). Let \(z=f_{\sigma_x}/A\), \(a_f=s-m_f\) and
\(a_i=s-m_i\). Integrating over the direction of the relative momentum
of the two on-shell gravitons gives the weight \(f(k-1)\) derived in
Appendix~\ref{app:bubble-derivation}. The resulting matrix element is
specified by
\begin{align}
 f(r)&=-\frac{r^4+2r^3-r^2-2r+120}
              {2r(r-3)(r-2)(r-1)(r+1)(r+2)},\label{fkdefinition}\\
 F_n(z)&=-4\!\sum_{\substack{5\le k\le n\\ k\ {\rm odd}}}
        \binom nk w^{k-1} f(k-1)(1-z^2)^2
        \big[(z-1)^{k-4}-(z+1)^{k-4}\big],\label{eq:Fn}\\
 \langle s,m_f|\mathcal U_n|s,m_i\rangle
 &=\frac{[y^{a_f}x^{a_i}]\,A^n F_n(z)}{\sqrt{\binom n{a_f}\binom n{a_i}}} .
 \label{eq:chthree-bubble-master}
\end{align}
The binomial coefficient counts the ways to choose \(k\) indices
among the \(n\) symmetric spinor indices. Multiplication by \(A^n\)
clears the denominators in \(F_n(z)\). Extracting the coefficient of
\(y^{a_f}x^{a_i}\) from this polynomial selects the specified final
and initial states. For \(k=5\), the difference in square brackets in
Eq.~\eqref{eq:Fn} is \(-2\). With \(f(4)=-1/3\), we find
\begin{equation}
 \left.F_n(z)\right|_{k=5}=-\frac{8}{3}\binom n5 w^4(1-z^2)^2 .
\end{equation}
Although this polynomial is quartic in \(z\), the contraction requires
five distinct indices. The factor \(\binom n5\) therefore sets the
threshold for \(\mathcal U_n\) at \(s=5/2\). Other contributions to
the bubble are already present at lower spin.

As a separate check of the spin decomposition, we take the normalized
photon trace of the sum of the covariant diagrams at \(w=0.01\) and
compare each coefficient with Eq.~\eqref{eq:chthree-allm}. For
\(s=0,\tfrac12,\ldots,10\), this comparison covers
\(20\sum_{n=0}^{20}(n+1)^2=66\,220\) complex entries. The largest
absolute difference is below \(1.36\times10^{-10}\) in units of \(g^2\).

For \(m_f=m_i+2\), only the term \(-S_+^2/4\) in \(Y^2\) contributes
to the matrix element of Eq.~\eqref{eq:chthree-B-zero}. Applying
the raising operator twice gives
\begin{equation}
 (\overline B_0)_{m_i+2,m_i}
 =8i\pi w^3
 \sqrt{(s-m_i)(s+m_i+1)(s-m_i-1)(s+m_i+2)} .
 \label{eq:chthree-B0-two}
\end{equation}
For \(s=1\), we obtain \((\overline B_0)_{+1,-1}=16i\pi w^3\),
consistent with \((Y^2)_{+1,-1}=-1/2\) in Appendix~\ref{app:spin-derivation}.

\subsection{One-loop amplitude for arbitrary incidence and spin transitions}
\label{sec:ch36-inclination}

In Sec.~\ref{spin3-sums} the spin quantization axis was tied to the
momentum transfer. We now prepare and measure the spin along a
fixed laboratory axis \(Z\) and allow the beam to be inclined to
the equatorial \(XY\) plane. By rotational covariance, the
same scalar loop integrals apply to every orientation. We rotate the
spin operators in Eq.~\eqref{eq:chthree-allm} and evaluate their matrix
elements between \(|s,m_i\rangle_Z\) and \(|s,m_f\rangle_Z\).
The photon polarization basis rotates with the scattering plane,
and we take the same normalized helicity trace as before.

\begin{figure}[htbp]
 \centering
 \includegraphics[trim=0 110bp 0 50,clip,width=.70\linewidth]{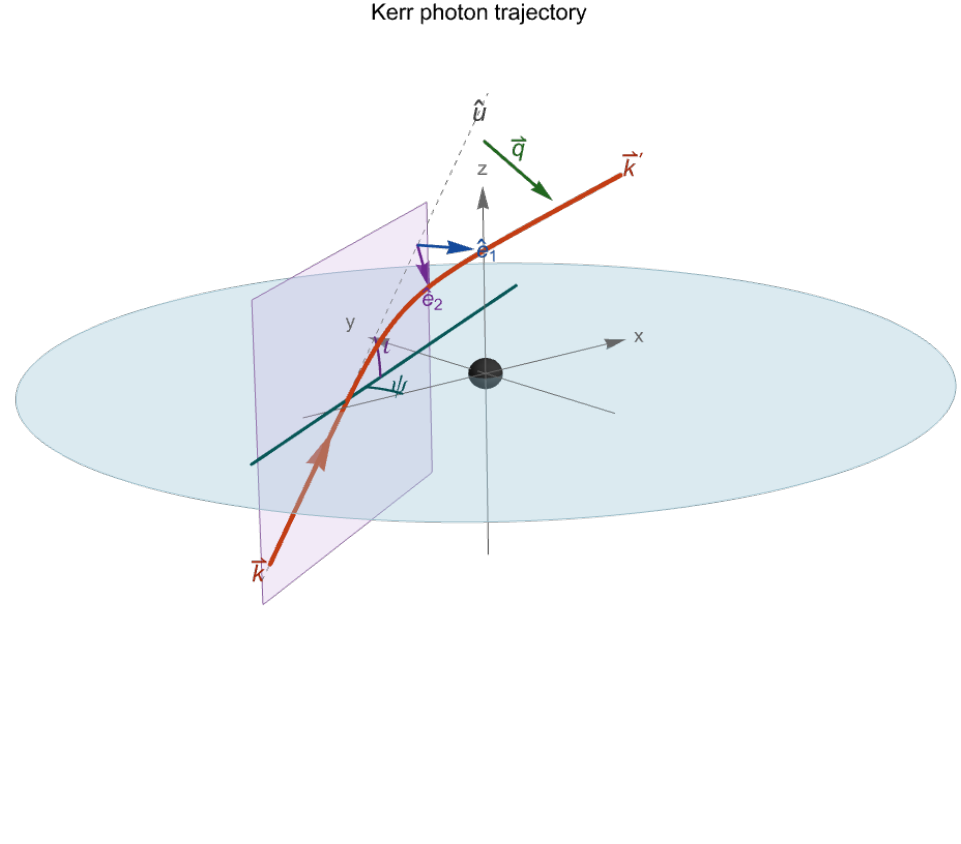}
 \caption{Geometry of photon scattering at inclined incidence.
 The angle \(\iota\) measures the inclination of the beam reference
 direction \(\hat{\boldsymbol u}\) to the equatorial plane, and \(\psi\)
 is its azimuth. The green arrow shows the change in photon momentum,
 \(\boldsymbol k'-\boldsymbol k=-\boldsymbol q\). The blue and purple
 arrows point along \(-\hat{\boldsymbol e}_1\) and
 \(-\hat{\boldsymbol e}_2\) of Eq.~\eqref{eq:ch36-directions}.}
 \label{fig:inclination-geometry}
\end{figure}

Let \(\iota\) be the signed inclination of the beam reference direction
\(\hat{\boldsymbol u}\) to the equatorial plane and \(\psi\) its
azimuth measured from the positive \(X\) axis
(Fig.~\ref{fig:inclination-geometry}). In the plane perpendicular to
\(\hat{\boldsymbol u}\), we measure the azimuth \(\varphi\) of the
transverse momentum transfer from \(\hat{\boldsymbol e}_1\) toward
\(\hat{\boldsymbol e}_2\). The corresponding unit vectors are
\begin{equation}
\begin{aligned}
 \hat{\boldsymbol u}
 &=(\cos\iota\cos\psi,\ \cos\iota\sin\psi,\ \sin\iota),\\
 \hat{\boldsymbol e}_1
 &=(-\sin\psi,\ \cos\psi,\ 0),\qquad
 \hat{\boldsymbol e}_2=\hat{\boldsymbol u}\times\hat{\boldsymbol e}_1,\\
 \hat{\boldsymbol t}
 &=\cos\varphi\,\hat{\boldsymbol e}_1
   +\sin\varphi\,\hat{\boldsymbol e}_2,\qquad
 \hat{\boldsymbol v}=\hat{\boldsymbol u}\times\hat{\boldsymbol t}.
\end{aligned}
\label{eq:ch36-directions}
\end{equation}
Here \(\hat{\boldsymbol t}\) points along the transverse projection of
\(\boldsymbol q=\boldsymbol k-\boldsymbol k'\), and \(\hat{\boldsymbol v}\)
is the oriented normal to the scattering plane. Equatorial scattering
corresponds to \(\iota=0\) and \(\varphi=0\) or \(\pi\). At axial
incidence \(\psi\) fixes the orientation of the transverse basis.

The momentum transfer is exactly transverse to the Breit-frame
bisector. For other choices of \(\hat{\boldsymbol u}\) it can have
a longitudinal component. We describe this tilt by writing
\(\hat{\boldsymbol q}=\cos\alpha_q\,\hat{\boldsymbol t}
 +\sin\alpha_q\,\hat{\boldsymbol u}\), with \(\alpha_q\to0\) as \(Q\to0\).
Let \(\boldsymbol S=(S_X,S_Y,S_Z)\) denote the spin generators in
the laboratory frame. The rotation \(U\) that takes the local \(z\)
axis to \(\hat{\boldsymbol q}\) acts on \(X=S_x\) and \(Y=-S_y\)
according to
\begin{equation}
\begin{aligned}
 U&=e^{-i\psi S_Z}e^{i\iota S_Y}
     e^{-i(\varphi-\pi/2)S_X}e^{-i\alpha_q S_Y},\\
 UXU^\dagger
 &=\boldsymbol S\cdot
   (\cos\alpha_q\,\hat{\boldsymbol u}-\sin\alpha_q\,\hat{\boldsymbol t}),\\
 UYU^\dagger&=\boldsymbol S\cdot\hat{\boldsymbol v}.
\end{aligned}
\label{eq:ch36-rotation}
\end{equation}
For example, at \(\psi=\varphi=0\) we have
\(UYU^\dagger=-\sin\iota\,S_X+\cos\iota\,S_Z\). The \(S_Z\) term
preserves the spin projection, while \(S_X\) can change it by one
unit. For the transitions \(m_i\to m_i\) and \(m_i\to m_i+1\),
\(\overline B_{-1}=-64\pi w^3Y\) gives the following coefficients of
\(L/Q\) in units of \(g^2\),
\begin{equation}
\begin{aligned}
 [U\overline B_{-1}U^\dagger]_{m_i,m_i}&=-64\pi w^3m_i\cos\iota,\\
 [U\overline B_{-1}U^\dagger]_{m_i+1,m_i}
 &=32\pi w^3\sin\iota\sqrt{(s-m_i)(s+m_i+1)} .
\end{aligned}
\end{equation}
As \(Q\) varies, the tilt depends on which direction we hold fixed.
To first order in \(Q\) this dependence is specified by
\begin{equation}
 \eta\equiv\lim_{Q\to0}\frac{\alpha_q}{Q}
 =\begin{cases}
 (1+w)/(2w), & \text{incident direction in the source rest frame},\\
 1/(2w), & \text{incident direction in the Breit frame},\\
 0, & \text{beam bisector in the Breit frame}.
 \end{cases}
 \label{eq:ch36-eta}
\end{equation}
For the Fourier transform we take \(\hat{\boldsymbol u}\) along the
Breit-frame bisector (\(\eta=0\)). It coincides with the incident
direction in the forward limit.

Write \(S_a=\boldsymbol S\cdot\hat{\boldsymbol a}\) for \(a=u,t,v\).
Through order \(Q^0\), Eqs.~\eqref{eq:chthree-B}--\eqref{eq:chthree-H}
contain only \(I\) and powers of \(Y\), whose rotations are independent
of \(\alpha_q\). At order \(Q\), only the \(X^2\) term in
\(\overline H_1\) depends on the tilt. Through order \(Q^2\), all
dependence on \(\eta\) therefore follows from the expansion
\begin{equation}
 Q(UXU^\dagger)^2
 =Q S_u^2-\eta Q^2(S_uS_t+S_tS_u)+O(Q^3).
\end{equation}

\newpage
\paragraph{Spin matrix elements along an arbitrary direction.}
For a given direction \(\hat{\boldsymbol n}\), we can evaluate all
powers of \(\boldsymbol S\cdot\hat{\boldsymbol n}\) using the same
projectors. Inserting a complete set of spin eigenstates along
\(\hat{\boldsymbol n}\) gives
\begin{equation}
\begin{aligned}
 M_r(\hat{\boldsymbol n})
 &={}_Z\!\langle s,m_f|
   (\boldsymbol S\cdot\hat{\boldsymbol n})^r|s,m_i\rangle_Z
 =\sum_{j=0}^{n}(s-j)^r W_j(\hat{\boldsymbol n}),\\
 W_j(\hat{\boldsymbol n})
 &={}_Z\!\langle s,m_f|s,s-j\rangle_{\hat n}
    {}_{\hat n}\!\langle s,s-j|s,m_i\rangle_Z ,
 \qquad n=2s .
\end{aligned}
\end{equation}
Thus \(W_j\) is the laboratory matrix element of the projector onto
spin projection \(s-j\) along \(\hat{\boldsymbol n}\). On a single
spinor index the two projectors are
\(P_\pm=(I_2\pm\hat{\boldsymbol n}\cdot\boldsymbol\sigma)/2\).
To select the \(j\) indices with spin down along \(\hat{\boldsymbol n}\),
we attach a factor \(\zeta\) to each \(P_-\). With
\(a_f=s-m_f,\ a_i=s-m_i\), Eq.~\eqref{eq:spin-project} gives
\begin{equation}
 W_j(\hat{\boldsymbol n})
 =\frac{[y^{a_f}x^{a_i}\zeta^j]\,
    [f_{P_+}(y,x)+\zeta f_{P_-}(y,x)]^n}
    {\sqrt{\binom n{a_f}\binom n{a_i}}},
 \qquad 0\leq j\leq n .
 \label{eq:ch36-weights}
\end{equation}
The powers of \(y\) and \(x\) select the final and initial spin states
along \(Z\), respectively. Completeness gives
\(\sum_j W_j=\delta_{m_fm_i}\).

In addition to powers of a single spin component, the amplitude
contains products of components along different axes. To evaluate
both types of matrix element, we define
\begin{equation}
\begin{aligned}
 v_r&=M_r(\hat{\boldsymbol v})\quad(r=1,2,3,4),
 \qquad x_2=M_2(\hat{\boldsymbol u}),\\
 h_3&=M_3\!\left(\frac{\hat{\boldsymbol v}+\hat{\boldsymbol u}}{\sqrt2}\right)
     +M_3\!\left(\frac{\hat{\boldsymbol v}-\hat{\boldsymbol u}}{\sqrt2}\right),\\
 t_2&=M_2\!\left(\frac{\hat{\boldsymbol u}+\hat{\boldsymbol t}}{\sqrt2}\right)
     -M_2\!\left(\frac{\hat{\boldsymbol u}-\hat{\boldsymbol t}}{\sqrt2}\right).
\end{aligned}
\label{eq:ch36-moments}
\end{equation}
The sums and differences in \(h_3\) and \(t_2\) preserve the order
of the spin operators when the powers are expanded. In particular,
\begin{equation}
 [\operatorname{Sym}(S_vS_u^2)]_{fi}
   =\frac{\sqrt{2}\,h_3-v_3}{3},
 \qquad [S_uS_t+S_tS_u]_{fi}=t_2 .
\end{equation}

The bubble operator \(\mathcal U_n\) is diagonal in the basis of
spin eigenstates along the Breit-frame bisector. Since it multiplies
\(Q^2L\), a tilt of order \(Q\) in the projectors affects the amplitude
only beyond the order retained here. We may therefore evaluate the
projectors along \(\hat{\boldsymbol u}\). Denoting the eigenvalue for
spin projection \(s-j\) by \(\rho_{nj}(w)\), we obtain
\begin{equation}
\begin{aligned}
 \rho_{nj}(w)
 &=8\!\sum_{\substack{5\leq k\leq n\\ k\ {\rm odd}}}
 \frac{(2w)^{k-1}f(k-1)}{\binom{k}{2}}
 \left[
 \binom{j}{2}\binom{n-j}{k-2}
 +\binom{j}{k-2}\binom{n-j}{2}
 \right],\\
 \mathcal U_{fi}(\hat{\boldsymbol u};w)
 &=\sum_{j=0}^{n}\rho_{nj}(w)\,W_j(\hat{\boldsymbol u}).
\end{aligned}
\label{eq:ch36-bubble}
\end{equation}
Here \(f(k-1)\) is given in Eq.~\eqref{fkdefinition}, and binomial
coefficients outside their allowed range vanish.
Appendix~\ref{app:bubble-derivation} derives the eigenvalues from the
generating polynomial in Eq.~\eqref{eq:Fn}.

For \(s=5/2\), the sum contains only \(k=5\). The two products of
binomial coefficients then select \(j=2\) and \(j=3\), respectively.
With \(f(4)=-1/3\), Eq.~\eqref{eq:ch36-bubble} reduces to
\begin{equation}
 \rho_{5,2}=\rho_{5,3}=-\frac{64}{15}w^4,\qquad
 \mathcal U_{fi}=-\frac{64}{15}w^4
       \big[W_2(\hat{\boldsymbol u})+W_3(\hat{\boldsymbol u})\big].
\end{equation}
The two nonzero eigenvalues are equal. All dependence on the direction
of the beam and the choice of spin states resides in \(W_2\) and \(W_3\).

\paragraph{The amplitude for a specified transition.}
For any finite \(s\), we evaluate the weights in
Eq.~\eqref{eq:ch36-weights} between the same initial and final states
for every direction in Eq.~\eqref{eq:ch36-moments}. The sums weighted
by \((s-j)^r\) determine \(v_r,x_2,h_3,t_2\), while the sum weighted
by \(\rho_{nj}(w)\) gives \(\mathcal U_{fi}\). The identity contributes
\(\delta_{fi}=\delta_{m_fm_i}\).

Substituting these matrix elements into Eq.~\eqref{eq:chthree-allm}
gives the long-range amplitude through order \(Q^2\) before subtraction
of the elastic iteration. We use \(R=\ln(2w)\) and \(\bar\mu=m\).
Equation~\eqref{spin3-soft-sum} gives the infrared pole without
\(L\) separately. The remaining terms are
\begin{equation}
\begin{aligned}
 \left.\frac{\mathcal A^{(1)}_{m_fm_i}(\iota,\psi,\varphi)}{g^2}\right|_{\rm transfer}
={}&\frac{64i\pi w^3\delta_{fi}}{Q^2}L
 +\frac{30\pi^2w^2\delta_{fi}-64\pi w^3v_1 L}{Q}\\[2pt]
&+40i\pi^2w^2v_1
 +\big[-w^2(96R+256/15)\delta_{fi}-32i\pi w^3v_2\big]L\\
&+32w^2\delta_{fi}L^2-16w^2\delta_{fi}\frac{L}{\epsilon_{\rm IR}}\\[2pt]
&+\pi^2 Q\left[
  \left(\frac{105}{4}w^2-15w+\frac52\right)\delta_{fi}
 -\frac{95}{4}w^2v_2+\frac{35}{4}w^2x_2\right]\\
&+QL\left\{\left[iw^2(224/15-96R)-8\pi w
     +\frac{16\pi}{3}w^3\right]v_1
     +\frac{32\pi}{3}w^3v_3\right\}\\
&+32iw^2v_1QL^2-16iw^2v_1Q\frac{L}{\epsilon_{\rm IR}}\\[2pt]
&+Q^2L\Bigg\{
 \left[(48w-16)R+32w^2+\frac{488w+214}{15}
       +\frac{2i\pi(1+2w)^2}{w}\right]\delta_{fi}\\
&\hspace{2.5em}
 +\left[w^2(48R-232/15)+i\pi\left(\frac{16}{3}w^3-8w\right)\right]v_2\\
&\hspace{2.5em}
 +(24w^2+8i\pi w)x_2+\frac{8i\pi}{3}w^3v_4
    +\mathcal U_{fi}(\hat{\boldsymbol u};w)\Bigg\}\\
&+Q^2 L^2\big[(2-16w)\delta_{fi}-16w^2v_2\big]\\
&+Q^2\frac{L}{\epsilon_{\rm IR}}
           \big[(4+8w)\delta_{fi}+8w^2v_2\big]\\[2pt]
&-i\pi^2Q^2\left[
 \frac{34}{3}w^2v_3-\frac{7\sqrt2}{3}w^2 h_3
 +\left(20w-5-\frac{50}{3}w^2\right)v_1\right]\\
&-\frac{35}{4}\pi^2w^2\eta\,t_2Q^2 .
\end{aligned}
\label{eq:ch36-master}
\end{equation}
For \(\iota=\psi=0\), \(\varphi=\pi/2\) and \(\eta=0\), the laboratory
axes coincide with those of Sec.~\ref{spin3-sums}. For \(s=0\) all
spin-dependent terms vanish, and the amplitude is independent of
the direction of incidence.

\section{Light deflection by a source of finite spin}
\label{sec:diagramresults}

We extract the deflection of unpolarized light from the elastic phase
for a source prepared in a specified spin state. For the classical
spin dipole we also determine the momentum change for a fixed incoming
ray.

\subsection{From the elastic scattering phase to the deflection angle}
\label{sec:deflection}
\label{sec:ch4-angular-deflection}

We take the Breit-frame bisector \(\hat{\mathbf k}=\hat{\boldsymbol u}\)
(\(\eta=0\)) as the beam axis and denote the photon energy in the source
rest frame by \(\omega=mw\). In the transverse basis of
Eq.~\eqref{eq:ch36-directions}, the momentum transfer and the impact
vector are
\begin{equation}
 \mathbf q_\perp=mQ(\hat{\mathbf e}_1\cos\varphi
                      +\hat{\mathbf e}_2\sin\varphi),\qquad
 \mathbf b=b(\hat{\mathbf e}_1\cos\phi_b+\hat{\mathbf e}_2\sin\phi_b).
\end{equation}
The Fourier conjugate \(\mathbf b\) points from the source to the nearest
point on the reference line parallel to the bisector. At fixed \(\phi_b\), we
integrate over \(\varphi\) using
\(\mathbf q_\perp\cdot\mathbf b=mQb\cos(\varphi-\phi_b)\).
The impact-parameter transforms of the tree and one-loop amplitudes are
\begin{equation}
 T_b^{(j)}=\frac{1}{4m\omega}
 \int\frac{\mathrm d^2\mathbf q_\perp}{(2\pi)^2}\,
 e^{-i\mathbf q_\perp\cdot\mathbf b}
 \mathcal M^{(j)}(\mathbf q_\perp),\qquad j=0,1 .
 \label{eq:ch4-transform}
\end{equation}
At order \(G^2\), expanding \(\mathbf1+iT_b=e^{i\chi}\) separates
the one-loop phase from the iteration of the tree phase~\cite{EikonalMatrix},
\begin{equation}
 \chi^{(0)}=T_b^{(0)},\qquad
 \chi^{(1)}=T_b^{(1)}-\frac{i}{2}\bigl(T_b^{(0)}\bigr)^2 .
 \label{eq:ch4-iter}
\end{equation}
The subtraction at order \(G^2\) leaves the order-\(G\) phase intact.
We form the matrix product in the full space of source spin and photon polarization
states before projection.
For a normalized source state \(|\Psi\rangle=\sum_m c_m|s,m\rangle_Z\)
and unpolarized light, the elastic phase is
\begin{equation}
 \Phi_\Psi(\mathbf b)=
 \left.\operatorname{Re}\frac12\sum_{\lambda=\pm1}
 \langle\Psi,\lambda|\chi^{(0)}+\chi^{(1)}|\Psi,\lambda\rangle
 \right|_{\rm finite,\,long\ range}.
 \label{eq:ch4-projected-phase}
\end{equation}
We use a common infrared regulator for the loop and the iteration
and retain the finite part of their difference. This virtual phase
excludes unresolved real soft-graviton emission. Since \(T_b^{(1)}\) enters
linearly, we may take its photon trace before performing the Fourier
transform. Projecting Eq.~\eqref{eq:ch36-master} onto the source
state then gives
\begin{equation}
 A_\Psi^{(1)}(Q,\varphi;\iota,\psi)
 =\sum_{m_f,m_i}c_{m_f}^*
 \mathcal A^{(1)}_{m_fm_i}(\iota,\psi,\varphi)c_{m_i}.
\end{equation}

We expand the amplitude in harmonics \(Q^dL^p e^{ih\varphi}\).
Differentiating the transform of \(Q^{2\nu}e^{ih\varphi}\) with respect
to \(\nu\) generates powers of \(L=\ln Q^2\). For \(b>0\), let
\(\mathcal F\) denote the transform in Eq.~\eqref{eq:ch4-transform}
without the factor \(1/(4m\omega)\). Appendix~\ref{app:angle-derivation}
gives the result
\begin{equation}
\begin{aligned}
 \mathcal F[Q^dL^p e^{ih\varphi}]
 &=\left.\partial_\nu^p K_h(\nu)\right|_{\nu=d/2},\\
 K_h(\nu)
 &=\frac{(-i)^{|h|}e^{ih\phi_b}}{\pi b^2}
 \left(\frac{4}{m^2b^2}\right)^\nu
 \frac{\Gamma(1+|h|/2+\nu)}{\Gamma(|h|/2-\nu)} .
\end{aligned}
\label{eq:ch4-hankel}
\end{equation}
For example, \(\mathcal F[1/q_\perp]=1/(2\pi b)\) for \(q_\perp=mQ\).
The first two derivatives of \(K_0\) at zero yield \(\mathcal F[L]=-1/(\pi b^2)\) and
\(\mathcal F[L^2]=4H_b/(\pi b^2)\), where
\(H_b=\ln(mb/2)+\gamma_E\) and \(\gamma_E\) is Euler's constant.
The tree pole gives \(\mathcal F[1/q_\perp^2]=\ln(b_\star/b)/(2\pi)\)
for an arbitrary infrared length \(b_\star\), so the leading phase is
\(4Gm\omega\ln(b_\star/b)\).

The phase of the inverse transform,
\(\mathbf q_\perp\cdot\mathbf b+\Phi_\Psi(\mathbf b)\), is stationary
when \(\mathbf q_\perp=-\nabla_{\mathbf b}\Phi_\Psi\).
Since \(q=k-k'\), the photon's transverse momentum changes by
\(-\mathbf q_\perp\). Taking inward deflection along
\(-\hat{\mathbf b}\) as positive and orienting the lateral axis along
\(\hat{\mathbf e}_\phi=\hat{\mathbf k}\times\hat{\mathbf b}\),
we obtain
\begin{equation}
 \begin{gathered}
 \theta_{\rm rad}=-\frac{1}{\omega}\frac{\partial\Phi_\Psi}{\partial b},
 \qquad
 \theta_{\rm side}=\frac{1}{\omega b}\frac{\partial\Phi_\Psi}{\partial\phi_b},\\
 \boldsymbol\theta_\perp=-\theta_{\rm rad}\hat{\mathbf b}
                    +\theta_{\rm side}\hat{\mathbf e}_\phi .
 \end{gathered}
 \label{eq:anglemap}
\end{equation}
The leading phase gives an inward deflection of \(4Gm/b\), independent
of \(b_\star\). A lateral phase gradient requires a nonzero azimuthal harmonic.

\paragraph{Fixed incoming ray.}
The angle between the incident direction and the Breit-frame bisector
is half the deflection angle. This difference is of order \(G\), so it
affects the leading impulse at order \(G^2\). Let \(\mathbf n\)
be the incident unit vector and \(\mathbf b_{\rm in}\) the perpendicular
from the source to the incoming asymptote. We set \(b=|\mathbf b_{\rm in}|\),
\(\mathbf e=\mathbf b_{\rm in}/b\), and \(\mathbf h=\mathbf n\times\mathbf e\).
In geometric optics we neglect source recoil and work to first order
in the source angular momentum \(\mathbf J\). The classical phase
generates the change in photon momentum \(\mathbf k\) through the
Poisson brackets~\cite[Eqs.~(4.6)--(4.8)]{JKL}
\begin{equation}
 \left.\Delta\mathbf k\right|_{G^2}
 =\{\Phi^{(1)},\mathbf k\}
 +\tfrac12\{\Phi^{(0)},\{\Phi^{(0)},\mathbf k\}\}.
 \label{eq:incoming-kick}
\end{equation}
The first bracket gives the one-loop gradient. The nested bracket
acts on the momentum and accounts for the change in the ray under the
tree interaction, even after the phase subtraction in Eq.~\eqref{eq:ch4-iter}.

Let \(\mathbf x\) denote the photon position. We write \(\mathbf n=\mathbf k/|\mathbf k|\)
and \(\mathbf b_{\rm in}=\mathbf x-\mathbf n(\mathbf n\cdot\mathbf x)\).
With \(J_b=\mathbf J\cdot\mathbf e\), \(J_h=\mathbf J\cdot\mathbf h\),
and \(J_n=\mathbf J\cdot\mathbf n\), the monopole and dipole phases are
\begin{equation}
 \Phi_M=4Gm|\mathbf k|\ln(b_\star/b),\qquad
 \Phi_J=\frac{4G}{b^2}\mathbf J\cdot(\mathbf k\times\mathbf x)
       =\frac{4G\omega J_h}{b}.
 \label{eq:incoming-generators}
\end{equation}
For \(\delta_A F=\{\Phi_A,F\}\), the canonical brackets give
\(\delta_A\mathbf k=\partial_{\mathbf x}\Phi_A\) and
\(\delta_A\mathbf x=-\partial_{\mathbf k}\Phi_A\).
We differentiate before setting \(\mathbf x=b\mathbf e\) and obtain
\begin{equation}
 \delta_M\mathbf k=-\frac{4Gm\omega}{b}\mathbf e,\qquad
 \delta_J\mathbf k=-\frac{4G\omega}{b^2}(J_h\mathbf e+J_b\mathbf h).
\end{equation}
Varying the unit vector \(\mathbf e=\mathbf b_{\rm in}/b\) gives
\(\delta_M\mathbf e=4Gm\mathbf n/b\) and
\(\mathbf h\cdot\delta_J\mathbf e=4GJ_n/b^2\).
The two mixed brackets thus contribute equally to the lateral deflection,
\begin{equation}
 \begin{aligned}
 \frac{\mathbf h\cdot\delta_M\delta_J\mathbf k}{2\omega}
 &=-\frac{2G}{b^2}\delta_M J_b=-\frac{8G^2mJ_n}{b^3},\\
 \frac{\mathbf h\cdot\delta_J\delta_M\mathbf k}{2\omega}
 &=-\frac{2Gm}{b}\mathbf h\cdot\delta_J\mathbf e
 =-\frac{8G^2mJ_n}{b^3}.
 \end{aligned}
 \label{eq:mixed-brackets}
\end{equation}
Both radial projections vanish. Including the gradient of
\(\Phi^{(1)}_{\rm dip}=5\pi G^2m\omega J_h/b^2\)
(Appendix~\ref{app:angle-derivation}), we obtain the classical dipole
contribution for a fixed incoming ray~\cite{JKL},
\begin{equation}
 (\Delta\theta_{\rm rad},\theta_{\rm side})_{G^2J,\,\rm in}
   =\frac{G^2m}{b^3}\bigl(10\pi J_h,-5\pi J_b-16J_n\bigr).
 \label{eq:fixed-dipole}
\end{equation}
The \(J_n\) term vanishes for equatorial incidence. Varying \(\eta\)
in Eq.~\eqref{eq:ch36-master} cannot produce it because the
coefficient of \(\eta\) is quadratic in spin.

\subsection{Equatorial deflection at arbitrary finite spin}
\label{sec:equatorial-projection}

For \(\hat{\mathbf k}=\hat{\mathbf X}\) and \(\mathbf b=b\hat{\mathbf Y}\),
the photon's orbital angular momentum points along \(-Z\).
The fully polarized source states \(|s,-s\rangle_Z\) and
\(|s,+s\rangle_Z\) therefore give prograde and retrograde scattering,
respectively. We denote the two radial deflections by \(\theta_-\)
and \(\theta_+\), and the spinless angle at the same \(m,b,w\) by
\(\theta_0\) (Appendix~\ref{app:literature-comparison}). We define
\begin{equation}
 D=\frac{\theta_+-\theta_-}{2},\qquad
 E=\frac{\theta_++\theta_-}{2}-\theta_0,\qquad
 \theta_\sigma=\theta_0+E+\sigma D,\quad \sigma=\pm1 .
 \label{eq:equatorial-total}
\end{equation}
The half-difference \(D\) isolates the terms odd under spin reversal.
The mean shift \(E\) contains the spin-dependent even terms. We write
\(B=mb\), \(r_g=Gm\), \(\beta=b/r_g=B/g\), \(D=D_{\rm tree}+D_1\),
and \(E=E_{\rm tree}+E_1\). In the elastic tree amplitude we retain
multipoles through the quadrupole~\cite{KopeikinMultipole,ZschockeMultipole}.
The dipole and quadrupole determine \(D\) and \(E\), respectively,
\begin{equation}
 D_{\rm tree}=\frac{4gs}{B^2},\qquad
 E_{\rm tree}=\frac{4gs(s-\tfrac12)}{B^3}.
 \label{eq:astrotree}
\end{equation}
At one loop we project Eq.~\eqref{eq:ch36-master} onto the same
two spin states and use Eqs.~\eqref{eq:ch4-hankel}
and~\eqref{eq:anglemap} to obtain
\begin{align}
 D_1={}&\frac{10\pi g^2s}{B^3}
 +\frac{g^2s}{\pi B^4}
 \left(192H_b+144R-\frac{912}{5}\right)
 \nonumber\\
 &+\frac{3\pi g^2s}{8B^5}
 \left(72s^2-68s-44+\frac{80}{w}-\frac{20}{w^2}\right),
 \label{eq:astroodd}\\
 E_1={}&\frac{15\pi g^2(38s^2-13s)}{32B^4}
 \nonumber\\
 &+\frac{g^2}{\pi B^5}
 \left[s(6s-1)(64H_b+48R)
      -\frac{8s(954s-209)}{15}
      +\frac{4c_{2s}^{\perp}(w)}{w^2}\right].
 \label{eq:astroeven}
\end{align}
\paragraph{Two-graviton bubble.}
The last term in Eq.~\eqref{eq:astroeven} comes from the operator
\(\mathcal U_n\). For either equatorial orientation the spin is
perpendicular to the beam. Each spinor index then has equal weights
for the two projections along the beam. Thus \(W_j=2^{-n}\binom nj\),
and Eq.~\eqref{eq:ch36-bubble} gives
\begin{equation}
 c_n^\perp(w)
 =2^{-n}\sum_{j=0}^n\binom nj\rho_{nj}(w)
 =8\!\!\sum_{\substack{5\leq k\leq n\\ k\ {\rm odd}}}
    \binom nk w^{k-1}f(k-1),
 \label{eq:finite-bubble}
\end{equation}
where \(f\) is defined in Eq.~\eqref{fkdefinition}. The coefficient
is independent of \(\varphi\), so the transform of \(Q^2L\) simply
gives \(4/(\pi m^2b^4)\). After dividing by \(4m\omega\) and applying
\(-\partial_b/\omega\), we find
\begin{equation}
 \left.E_1\right|_{{\rm bub},\,k\geq5}
 =\frac{g^2}{\pi B^5}\mathcal R_n(w),\qquad
 \mathcal R_n(w)=\frac{4c_n^\perp(w)}{w^2},\qquad
 \left.D_1\right|_{{\rm bub},\,k\geq5}=0 .
 \label{eq:finitemap}
\end{equation}
The threshold imposed by \(k\ge5\) applies only to this contribution,
which first appears at \(s=5/2\). Lower-rank terms already shift the
mean at smaller spins. For \(n=5,6,7\) we find
\begin{equation}
 \mathcal R_5=-\frac{32}{3}w^2,\qquad
 \mathcal R_6=-64w^2,\qquad
 \mathcal R_7=-224w^2-\frac{10}{7}w^4 .
\end{equation}
Since \(f(k-1)<0\) for every odd \(k\ge5\), the bubble term isolated
above reduces the prograde and retrograde angles equally.

\paragraph{Classical limits.}
For a spinless source, the massive triangle contributes
\(30\pi^2G^2m^3\omega^2/q_\perp\), whose transform gives
\(\Phi^{(1)}_{\rm mass}=15\pi G^2m^2\omega/(4b)\).
Applying \(-\partial_b/\omega\) yields the second-order
Schwarzschild correction to the tree angle. In the geometric-optics
limit, the dipole terms in Eqs.~\eqref{eq:astrotree}
and~\eqref{eq:astroodd} yield the linear-in-spin Kerr splitting~\cite{Chen2022,Kim},
\begin{equation}
 \theta_{0,\rm cl}=\frac{4Gm}{b}+\frac{15\pi}{4}\left(\frac{Gm}{b}\right)^2,
 \qquad (2D)_{\rm cl,\,linear\ spin}
 =\frac{8Gs}{b^2}+\frac{20\pi G^2ms}{b^3}.
 \label{eq:massanddrag}
\end{equation}
Computing the spinless \(G^3\) term requires two loops~\cite{YangHuangTwoLoop}.

\subsection{Inclination dependence for a spin-one source}
\label{sec:inclined-projection}

To study how the lateral deflection depends on inclination
\cite{OffEquatorialKerr,KerrNewmanPN}, we prepare the source in
\(|1,1\rangle_Z\) and set \(\psi=0\). With \(c=\cos\iota\)
and \(\hat{\mathbf k}=(c,0,\sin\iota)\), the spin moments in
Eq.~\eqref{eq:ch36-moments} become
\begin{equation}
 v_1=v_3=c\cos\varphi,\qquad
 v_2=v_4=\frac{1+c^2\cos^2\varphi}{2},\qquad
 x_2=1-\frac{c^2}{2}.
\end{equation}
For spin one, \(\operatorname{Sym}(S_vS_u^2)=S_v/3\) and
\(\mathcal U_2=0\), so only the harmonics \(|h|=0,1,2\) occur.
Defining the radial shift relative to the spinless angle by
\(\Delta\theta_{\rm rad}=\theta_{\rm rad}-\theta_0\), we find at tree level
\begin{equation}
\begin{aligned}
 \Delta\theta_{\rm rad}^{\rm tree}
 &=\frac{4g}{B^2}c\cos\phi_b+\frac{2g}{B^3}c^2\cos2\phi_b,\\
 \theta_{\rm side}^{\rm tree}
 &=-\frac{4g}{B^2}c\sin\phi_b-\frac{2g}{B^3}c^2\sin2\phi_b .
\end{aligned}
\label{eq:ch4-inclined-tree}
\end{equation}
To evaluate the classical dipole contribution for a specified incoming
ray, we take the incident direction \(\mathbf n\) in the \(XZ\) plane.
We use \(\iota\) for its inclination and \(\phi_b\) for the azimuth of
\(\mathbf b_{\rm in}\). For \(\mathbf J=J\hat{\mathbf Z}\), the spin
components in this basis are
\((J_b,J_h,J_n)=J(c\sin\phi_b,c\cos\phi_b,\sin\iota)\).
Equation~\eqref{eq:fixed-dipole} then gives
\begin{equation}
 (\Delta\theta_{\rm rad},\theta_{\rm side})_{G^2J,\,\rm in}
 =\frac{g^2 J}{B^3}
 (10\pi c\cos\phi_b,-5\pi c\sin\phi_b-16\sin\iota).
 \label{eq:ray-classical-scaling}
\end{equation}
For axial incidence the leading rotation of the orbital plane is
\(2GJ\int_{-\infty}^{\infty}d\ell/(b^2+\ell^2)^{3/2}=4GJ/b^2\)
along the unperturbed ray~\cite{KerrNull}. This rotation gives the
inward deflection \(4Gm/b\) a lateral component of
\(-(4Gm/b)(4GJ/b^2)\), in agreement with Eq.~\eqref{eq:ray-classical-scaling}.

We next evaluate the gradient of the one-loop phase for \(s=1\).
We denote the equatorial half-difference and mean shift by \(D_1(1),E_1(1)\), respectively.
The radial shift at axial incidence \(E_{\rm ax}\)
and the second harmonic coefficient \(A_2\) follow from
Eq.~\eqref{eq:ch4-hankel},
\begin{align}
 E_{\rm ax}&=\frac{75\pi g^2}{64B^4}
 +\frac{g^2}{\pi B^5}\left(128H_b+96R-\frac{1424}{15}\right),\\
 A_2(B)&=\frac{855\pi g^2}{128B^4}
 +\frac{g^2}{\pi B^5}\left(128H_b+96R-\frac{2384}{15}\right).
\end{align}
At arbitrary impact azimuth the radial shift is
\begin{equation}
\begin{aligned}
 \Delta\theta_{\rm rad}^{(1)}
 ={}&cD_1(1)\cos\phi_b+c^2 E_1(1)+(1-c^2)E_{\rm ax}\\
 &+c^2 A_2(B)(\cos2\phi_b-1).
\end{aligned}
\label{eq:spin1-general-rad}
\end{equation}
The azimuth-dependent part of the phase vanishes at infinity.
Integrating its radial derivative from \(b\) to infinity and then
differentiating with respect to \(\phi_b\) gives the lateral component,
\begin{equation}
 \theta_{\rm side}^{(1)}
 =-\frac1B\int_B^\infty \mathrm dB'\,
 \left[c\sin\phi_b\,D_1(1;B')
       +2c^2\sin2\phi_b\,A_2(B')\right],
 \label{eq:spin1-general-side}
\end{equation}
where \(D_1(1;B')\) denotes Eq.~\eqref{eq:astroodd} evaluated at
\(s=1\) and \(B=B'\). For \(\mathbf b=\pm b\hat{\mathbf Y}\), the
lateral \emph{gradient} vanishes and the radial shifts are
\(c^2 E_1(1)+(1-c^2)E_{\rm ax}\pm cD_1(1)\). Their separation decreases
as \(\cos\iota\), whereas the term proportional to \(J_n\) in
Eq.~\eqref{eq:fixed-dipole} survives at axial incidence.

\section{Numerical results}
\label{sec:applications}

We consider unpolarized light and quantize the source spin along
the laboratory \(Z\) axis. In the first three examples we set
\(g=10\) and \(w=0.01\). Let \(\theta_a^{(1)}\) denote the radial or lateral
component of the one-loop deflection obtained from the phase gradient
in the Breit frame. For elastic scattering at inclined incidence, we
replace the classical dipole term by Eq.~\eqref{eq:fixed-dipole}.
The retained order-\(G^2\) terms for \(m_i=m_f=\mu\) are then
\begin{equation}
 \theta_{\rm rad}^{[2]}=\theta_{\rm rad}^{(1)},\qquad
 \theta_{\rm side}^{[2]}=\theta_{\rm side}^{(1)}
       -\frac{16g^2\mu}{B^3}\sin\iota .
 \label{eq:retained-incoming}
\end{equation}
Since the mass monopole acts as the identity in spin space, the
mixed term depends only on \(\langle S_Z\rangle=\mu\).
Equation~\eqref{eq:retained-incoming} fixes the incoming ray only
for the classical dipole. The finite-wavelength and higher-multipole
terms remain phase gradients. For sources of astrophysical mass we
fix the photon wavelength and compare the equatorial splitting with
that of Kerr geodesics.

\subsection{Equatorial deflection at finite spin}
\label{sec:small-spin-app}

\begin{figure}[htbp]
 \centering
 \includegraphics[width=.87\linewidth]{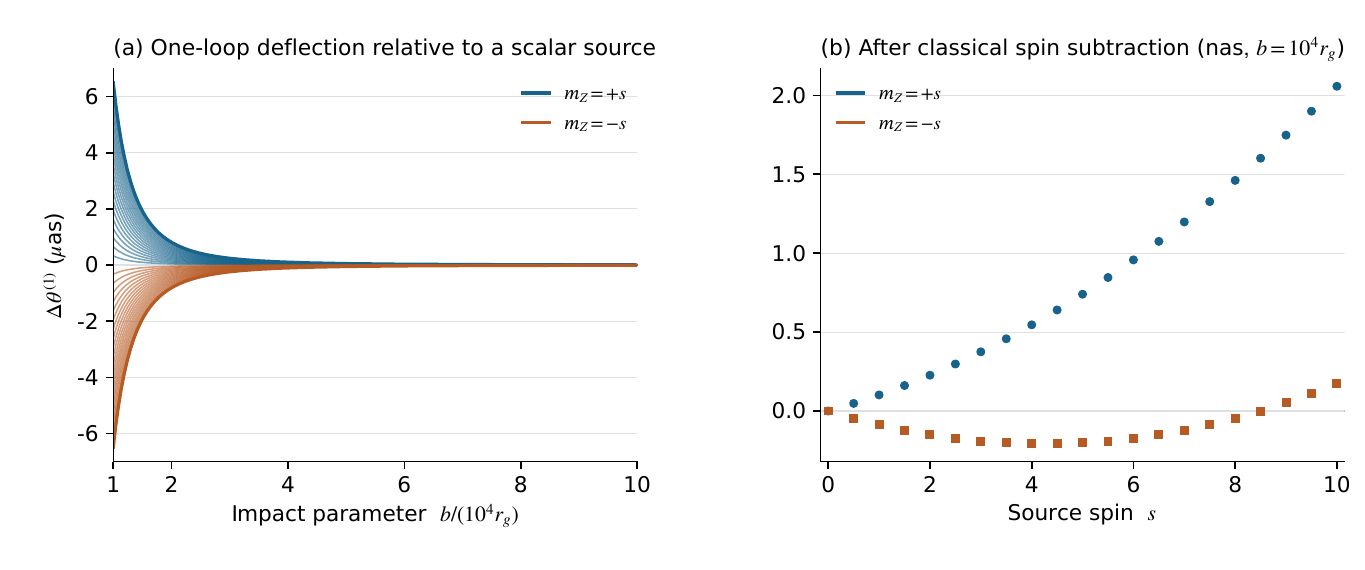}
 \caption{For \(s=0,\tfrac12,\ldots,10\), panel (a) shows the equatorial
 one-loop radial shifts relative to \(s=0\) in microarcseconds. The
 outermost curves correspond to \(s=10\). Blue denotes the retrograde
 branch (\(m_Z=+s\)) and orange the prograde branch (\(m_Z=-s\)).
 Panel (b) shows the residuals in nanoarcseconds after subtraction
 of the classical one-loop spin dipole at \(b=10^4r_g\).}
 \label{fig:spinwings}
\end{figure}

In the equatorial geometry \(\iota=\psi=\phi_b=0\), the one-loop
radial shifts relative to a spinless source are \(E_1+D_1\) for
the retrograde ray and \(E_1-D_1\) for the prograde ray.
Their separation grows with \(s\) and decreases with \(b\)
[Fig.~\ref{fig:spinwings}(a)]. In panel (b) we subtract the classical
one-loop dipole \(\pm D_{1,\rm cl}\) at \(b=10^4r_g\), leaving \(E_1\pm(D_1-D_{1,\rm cl})\).

For \(s=1\), the dipole contributes \(\pm 648\) nanoarcseconds (nas).
Subtracting it leaves \(+0.101837\) nas on the retrograde side and
\(-0.086646\) nas on the prograde side. The residual half-difference
is \(0.09424\) nas and the mean inward shift is \(0.00760\) nas.

As the spin increases, the mean shift \(E_1\) overtakes the residual
half-difference \(D_1-D_{1,\rm cl}\). Among the spins in
Fig.~\ref{fig:spinwings}(b), \(s=9\) is the first for which the
prograde residual is positive. At \(s=10\), the mean and the residual
half-difference are \(1.11494\) and \(0.94258\) nas, respectively.

The two-graviton bubble term isolated in Eq.~\eqref{eq:finitemap}
first contributes at \(s=5/2\). At this spin its contribution of
\(-7.00\times10^{-13}\) nas is too small to resolve against the full
mean shift \(E_1=+0.06228\) nas.

\subsection{Radial and lateral deflection at inclined incidence}
\label{sec:inclined-examples}

\begin{figure}[!htbp]
 \centering
 \includegraphics[width=\linewidth]{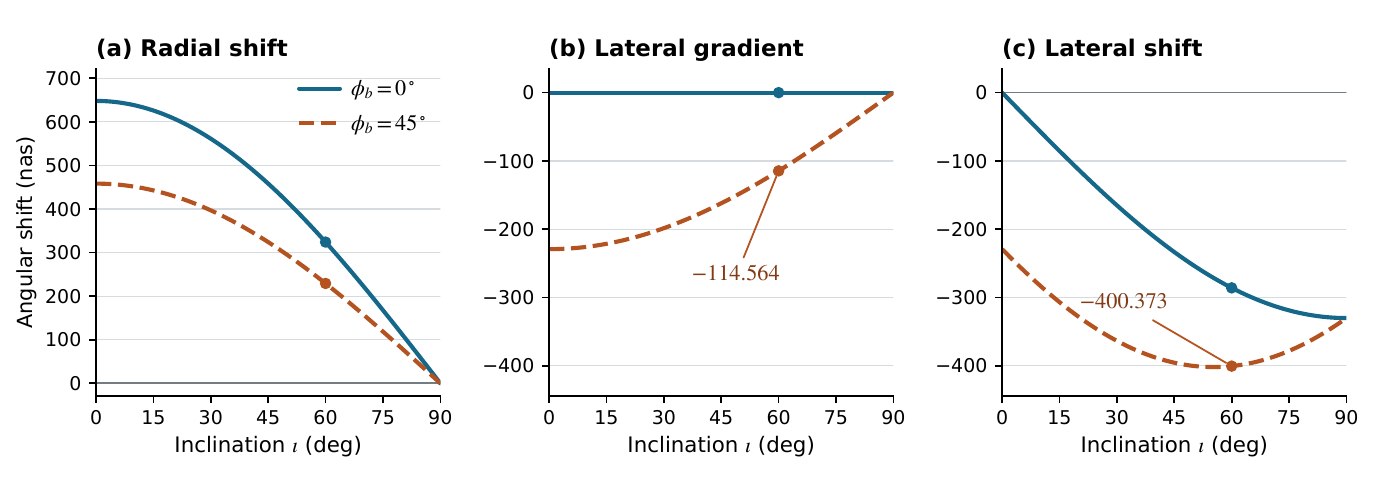}
 \caption{For a source in \(|1,1\rangle_Z\) at \(b=10^4r_g\), panel (a)
 shows the inward shift relative to \(s=0\). Panel (b) shows the lateral
 phase gradient divided by \(\omega\), and panel (c) includes the
 classical dipole correction for a fixed incoming ray from
 Eq.~\eqref{eq:retained-incoming}. Solid and dashed curves correspond
 to \(\phi_b=0^\circ\) and \(45^\circ\), respectively.
 The dots mark \(\iota=60^\circ\).}
 \label{fig:inclined-ray-bundle}
\end{figure}

We prepare the source in \(|1,1\rangle_Z\), set \(b=10^4r_g\),
and measure the impact azimuth from \(+\hat{\mathbf Y}\) toward
\(\mathbf n\times\hat{\mathbf Y}\), where
\(\mathbf n=(\cos\iota,0,\sin\iota)\). Writing \(c=\cos\iota\)
and using Eqs.~\eqref{eq:spin1-general-rad}--\eqref{eq:retained-incoming},
we find, in nanoarcseconds,
\begin{equation}
\begin{aligned}
 \Delta\theta_{\rm rad}^{[2]}
  &=0.000760024+648.094242\,c\cos\phi_b
    +c^2(0.00683524\cos^2\phi_b-0.00182285\sin^2\phi_b),\\
 \theta_{\rm side}^{(1)}
  &=-324.032853\,c\sin\phi_b-0.00288594\,c^2\sin(2\phi_b),\\
 \theta_{\rm side}^{[2]}
  &=\theta_{\rm side}^{(1)}-330.023690\sin\iota .
\end{aligned}
\end{equation}
For rays on opposite sides of the source along \(Y\), the radial
separation is \(1296.18848\cos\iota\) nas. The term proportional to
\(\sin\iota\) shifts the lateral component equally at both azimuths
shown in Fig.~\ref{fig:inclined-ray-bundle}(b),(c).

At a fixed inclination of \(\iota=60^\circ\), rotating the impact
vector from \(\phi_b=0^\circ\) to \(45^\circ\) changes the pair
\((\Delta\theta_{\rm rad}^{[2]},\theta_{\rm side}^{[2]})\)
from \((324.050,-285.809)\) to \((229.137,-400.373)\) nas.
At \(\phi_b=45^\circ\) the lateral phase gradient accounts for \(-114.564\) nas and the
mixed term adds \(-285.809\) nas. The classical dipole alone gives
\(-400.360\) nas. At axial incidence the phase is independent of
impact azimuth. Its lateral derivative vanishes and the mixed
term alone gives \(-330.024\) nas for both curves in panel (c).
The common radial shift is \(0.000760\) nas.

\subsection{Dependence on the initial and final magnetic quantum numbers}
\label{sec:spin5-transitions}

\begin{figure}[!ht]
 \centering
 \includegraphics[width=.94\linewidth]{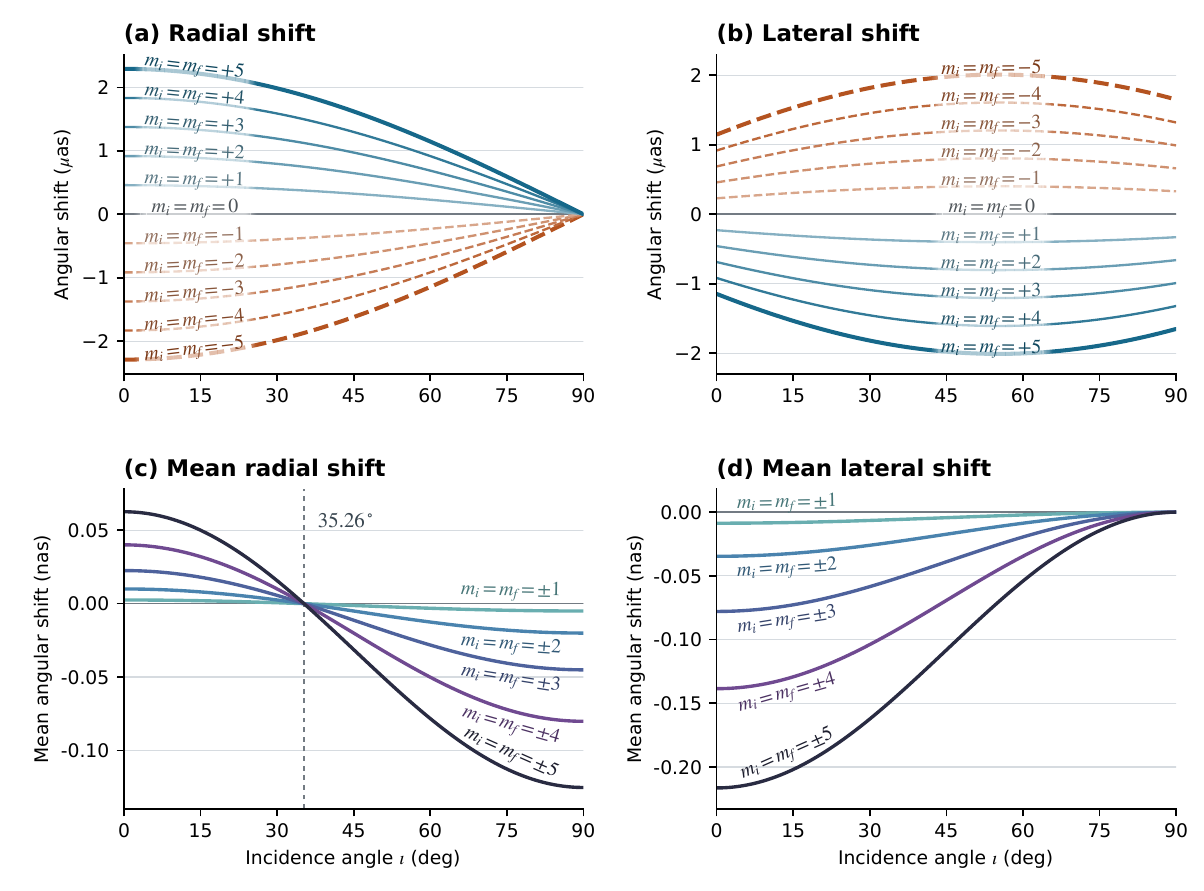}
 \caption{Panels (a) and (b) show the order-\(G^2\) radial and lateral
 shifts of Eq.~\eqref{eq:retained-incoming} for \(s=5\), \(m_i=m_f=\mu\),
 and \(\phi_b=45^\circ\), relative to \(\mu=0\) (gray).
 Solid blue and dashed orange curves denote positive and negative
 \(\mu\), respectively. Panels (c) and (d) show the mean shifts for
 \(\mu=\pm j\) in nanoarcseconds. The vertical line marks the common
 zero of the radial means.}
 \label{fig:s5-substates}
\end{figure}

We set \(s=5\) and \(b=10^4r_g\) in the geometry of
Sec.~\ref{sec:inclined-examples}. For \(m_f=m_i\), Fig.~\ref{fig:s5-substates}
shows the order-\(G^2\) elastic shifts relative to \(m_i=m_f=0\)
obtained from Eq.~\eqref{eq:retained-incoming}.

\begin{figure}[!ht]
 \centering
 \includegraphics[width=.95\linewidth]{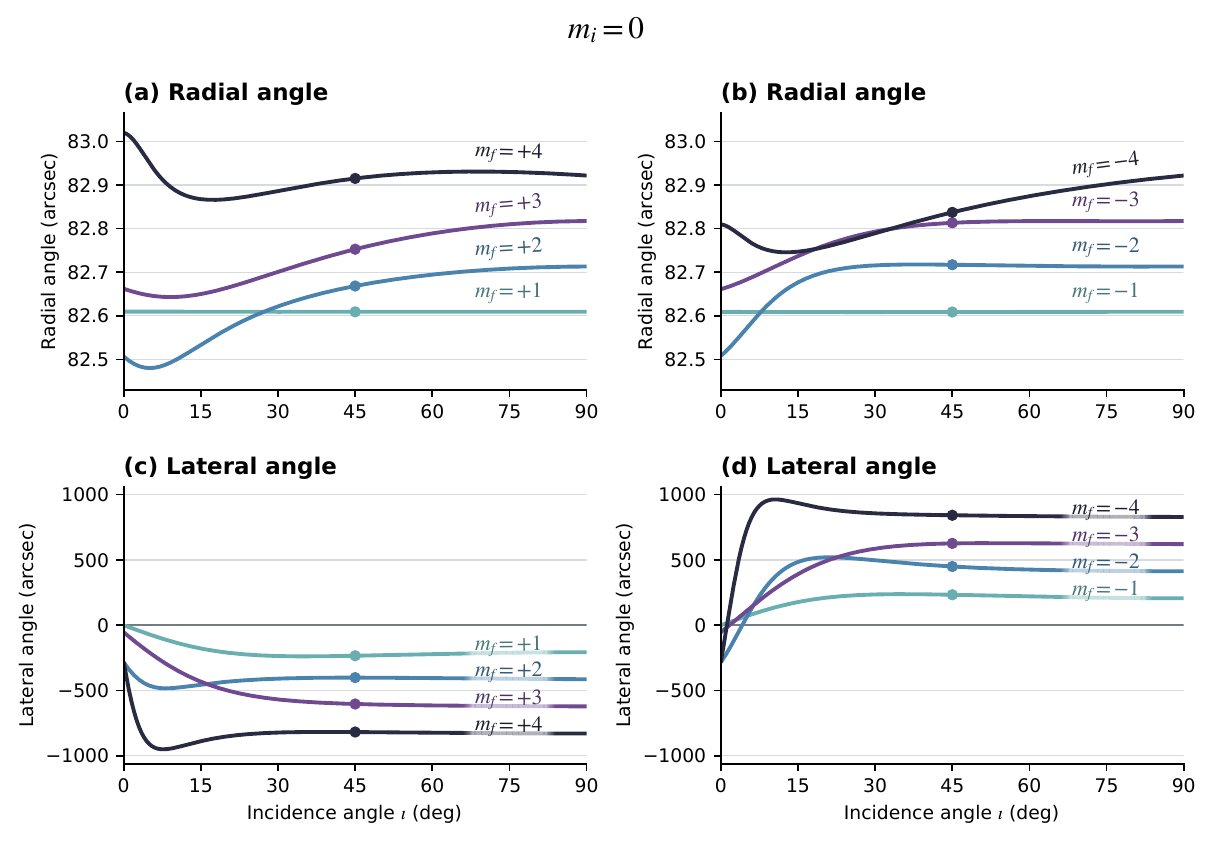}
 \caption{For a spin-five source initially in \(m_i=0\), the left and
 right columns show mean outgoing photon angles in arcseconds
 conditional on \(m_f=+j\) and \(-j\), respectively. The upper panels
 show the radial component and the lower panels the lateral component.
 The curves include tree--loop interference for a packet of radius
 \(0.1b\) centered at \(\mathbf b\) with \(\phi_b=30^\circ\).
 The dots mark \(\iota=45^\circ\).}
 \label{fig:s5-final-states}
\end{figure}

For \(m_f\ne m_i\), we compute the mean photon deflection conditional
on the final spin projection \(m_f\) (Fig.~\ref{fig:s5-final-states}).
We use a wave packet of radius \(0.1b\) centered at \(\mathbf b\).
Let \(N\) and \(J_a\) denote the channel weight and the dimensionless
transverse current defined in Eq.~\eqref{eq:s504-current}. The mean
transverse momentum in this channel is \(J_a/(bN)\)~\cite{KMOC}.
Dividing by the photon energy gives
\(\Theta_a=J_a/(wB\,N)\) for \(a=\mathrm{rad},\mathrm{side}\).

The identity in \(\mathbf1+iT_b\) cannot change the spin projection,
so both \(J_a\) and \(N\) start at order \(G^2\). We retain the
interference of the full long-range tree pole with the finite virtual
one-loop amplitude in both quantities and expand their ratio through
order \(G\). The order-\(G^2\) elastic correction in
Eq.~\eqref{eq:retained-incoming} therefore does not enter.
Appendix~\ref{app:spin5-angles} gives the calculation for
\(0\to+4\) at \(\iota=45^\circ\).

\clearpage

\paragraph{Fixed magnetic substate.}
At \(\phi_b=45^\circ\) we compare the eleven substates \(m_i=m_f=\mu\)
with \(\mu=0\) in the same spin-five multiplet. For each component
\(a=\mathrm{rad},\mathrm{side}\), we define the shift and its mean
over opposite projections by
\begin{equation}
 \delta\theta_a(\mu)=\theta_a^{[2]}(\mu)-\theta_a^{[2]}(0),
 \qquad e_a(j)=\frac{\delta\theta_a(+j)+\delta\theta_a(-j)}{2},
 \quad j=1,\ldots,5 .
\end{equation}
The classical dipole correction adds \(-0.330024\,\mu\sin\iota\) microarcseconds
to the lateral component. At axial incidence the \(\mu=\pm5\) rays
therefore have lateral shifts of \(\mp1.65012\) microarcseconds
[Fig.~\ref{fig:s5-substates}(b)]. Averaging opposite projections
cancels this correction. At \(90^\circ\) each pair has equal radial
angles and opposite lateral shifts along the local axis \(\mathbf h\).

At \(\phi_b=45^\circ\) the \(\cos 2\phi_b\) harmonic vanishes. The
quadratic spin moments then give a factor \(j^2(1-3\sin^2\iota)\),
which explains why all five radial means change sign near
\(35.26^\circ\). At \(90^\circ\), \(e_{\rm side}=0\) and
\(e_{\rm rad}(5)=-0.12531\) nas.

\paragraph{Fixed initial substate.}
Figure~\ref{fig:s5-substates} gives elastic shifts relative to
\(\mu=0\). In Fig.~\ref{fig:s5-final-states} we plot the conditional
mean angles directly. We prepare the
source in \(m_i=0\), set \(\phi_b=30^\circ\), and select the eight
final substates \(m_f=\pm1,\ldots,\pm4\). Changing \(m_f\) has little
effect on the radial angle but can reverse the lateral component.
For example, at \(\iota=45^\circ\) we find
\begin{equation}
 \bigl(\Theta_{\rm rad},\Theta_{\rm side}\bigr)=
 \begin{cases}
 (82.609,-233.633)\ \mathrm{arcsec}, & 0\to+1,\\
 (82.609,+233.560)\ \mathrm{arcsec}, & 0\to-1 .
 \end{cases}
\end{equation}
At the same inclination, selecting $m_f=+4$ or $-4$ gives lateral
angles of $-817.672$ and $+842.185$ arcsec, respectively, while both
radial angles remain close to $83$ arcsec.

\clearpage

Most of the lateral deflection comes from the azimuthal dependence
of the phase of the selected tree amplitude. At \(45^\circ\) the tree
contribution to the lateral angle for \(0\to+1\) is \(-233.597\)
arcsec, and interference changes it by only \(-0.036\) arcsec.
The tree weight \(N_0\) for \(0\to+4\) is only
\(3.5\times10^{-28}\) times that for \(0\to+1\). In this rare channel,
interference accounts for nearly the entire radial angle, making
the prediction sensitive to the perturbative truncation
[Eq.~\eqref{eq:s504-angle}].
\paragraph{Fixed change in projection.}
To isolate the dependence on the initial substate, we hold
\(\Delta m_Z=m_f-m_i=+1\) fixed and vary \(m_i=-5,\ldots,4\).
The ten conditional mean directions nearly coincide for the same packet.
We resolve their differences by subtracting the \(0\to1\) result at
each inclination,
\begin{equation}
 \delta\Theta_a(m_i)=
 \Theta_a(m_i\to m_i+1)-\Theta_a(0\to1).
\end{equation}

\begin{figure}[!ht]
 \centering
 \includegraphics[width=\linewidth]{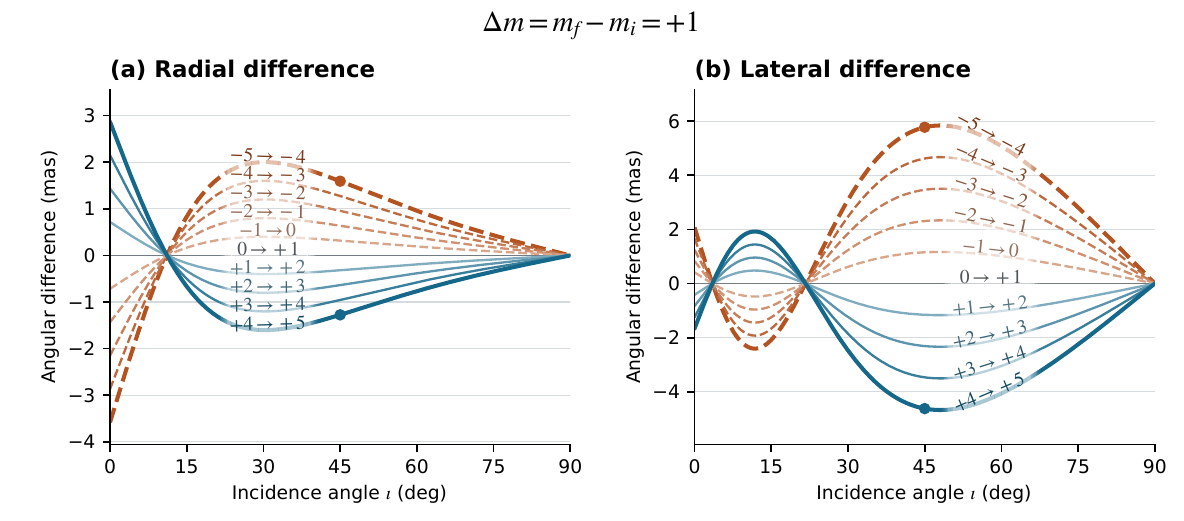}
 \caption{For $m_f-m_i=1$, panels (a) and (b) show the radial and
 lateral angular differences relative to $0\to1$ (gray line).
 Solid blue curves correspond to $m_i=1,\ldots,4$ and dashed orange
 curves to $m_i=-1,\ldots,-5$. Darker curves have larger $|m_i|$.
 The dots mark the two extreme initial projections at $\iota=45^\circ$.
 Both panels use the packet and geometry of Fig.~\ref{fig:s5-final-states}.}
 \label{fig:s5-unit-transitions}
\end{figure}

Figure~\ref{fig:s5-unit-transitions} shows that both components
depend on \(m_i\) even for a fixed change in projection. At
\(\iota=45^\circ\) the angles for \(-5\to-4\) exceed those for
\(4\to5\) by \(2.87\) milliarcseconds (mas) radially and \(10.39\) mas
laterally. At axial incidence the ten mean directions coincide on the
scale of the figure, with a radial spread of \(8.3\times10^{-5}\) mas.

\subsection{Equatorial deflection at astrophysical masses}
\label{sec:astro}

With the source spin along \(+Z\) and the beam bisector along \(+X\),
the rays at \(-b\hat{\mathbf Y}\) and \(+b\hat{\mathbf Y}\) are
prograde and retrograde, respectively. At every finite \(s\),
the spin-even terms cancel in \(2D=\theta_{\rm retro}-\theta_{\rm pro}\)
[Eq.~\eqref{eq:equatorial-total}]. We set \(\lambda=550\,\mathrm{nm}\)
in the source rest frame, so \(f=c/\lambda\simeq5.45\times10^{14}\,\mathrm{Hz}\).
Restoring \(c\) and \(\hbar\), we write the parameters of
Sec.~\ref{sec:equatorial-projection} in terms of the physical quantities,
\begin{equation}
 \begin{aligned}
 r_g&=\frac{Gm}{c^2},& \beta&=\frac{b}{r_g},&
 \chi_{\rm BH}&=\frac{c|J|}{Gm^2},& \nu&=\frac{2\pi r_g}{\lambda},\\
 g&=\frac{Gm^2}{\hbar c},& B&=\frac{mcb}{\hbar}=\beta g,&
 s&=\frac{|J|}{\hbar}=\chi_{\rm BH}g,& w&=\frac{hf}{mc^2}=\frac{\nu}{g}.
 \end{aligned}
 \label{eq:astro-conversion}
\end{equation}
For all three masses considered below, the photon energy is small
compared with \(mc^2\) (\(w\ll1\)) and the wavelength is short compared
with \(b\) (\(Bw=2\pi b/\lambda\gg1\)).

\paragraph{Equatorial splitting.}
Treating \(s\) as continuous in Eqs.~\eqref{eq:astrotree} and~\eqref{eq:astroodd},
we take \(g\to\infty\) at fixed \(\chi_{\rm BH},\beta,\nu\) and obtain
\begin{equation}
 (2D)_{\rm ret}=\frac{8\chi_{\rm BH}}{\beta^2}
    +\frac{20\pi\chi_{\rm BH}}{\beta^3}
    +\frac{54\pi\chi_{\rm BH}^3}{\beta^5}
    -\frac{15\pi\chi_{\rm BH}}{\beta^5\nu^2}
    +O\!\left(\frac{\ln g}{g}\right).
 \label{eq:astro-split-si}
\end{equation}
The first two terms are the classical tree and one-loop contributions
linear in spin. At fixed \(\chi_{\rm BH}\), they scale as \(m^2\)
and \(m^3\) for fixed \(b\) and are independent of mass for fixed \(\beta\).
The next two terms give the cubic spin and finite-wavelength corrections.
The remainder describes only the large-\(g\) behavior of the retained terms.

\begin{figure}[t]
 \centering
 \includegraphics[width=.90\linewidth]{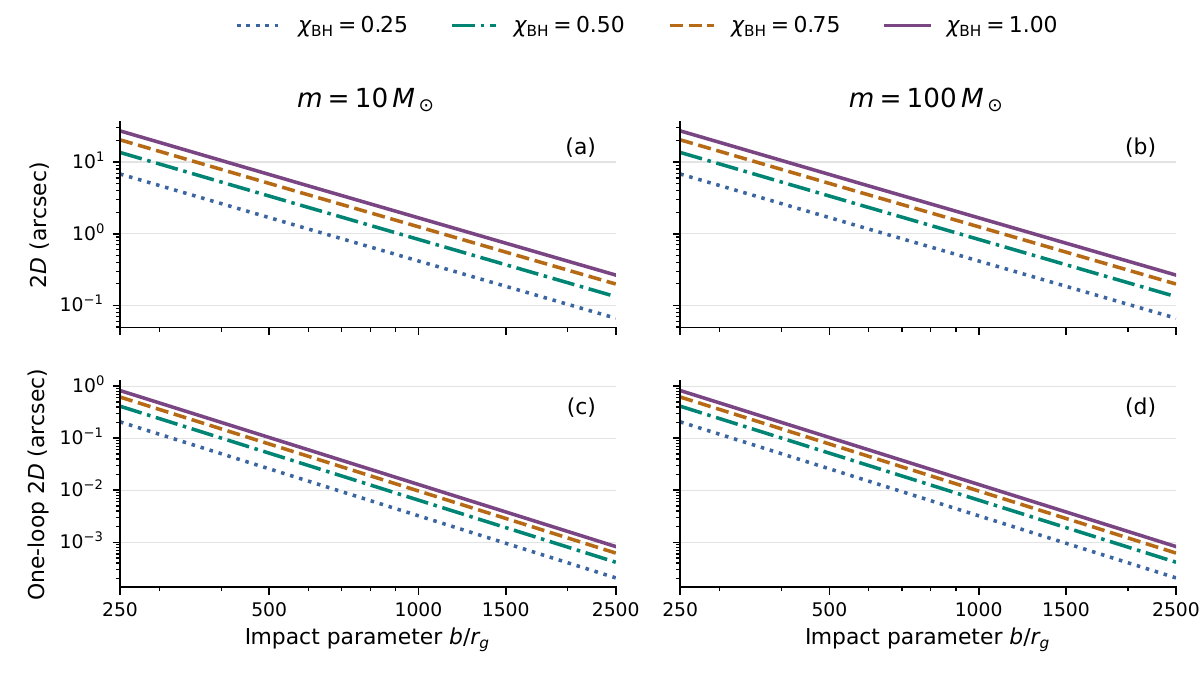}
 \caption{The curves show the equatorial splitting (retrograde minus
 prograde) from the retained multipoles at $\lambda=550\,\mathrm{nm}$.
 The left and right columns correspond to $10M_\odot$ and $100M_\odot$,
 respectively. Panels (a) and (b) give the tree plus one-loop splitting
 and panels (c) and (d) its one-loop contribution, all in arcseconds.}
 \label{fig:stellarfixed}
\end{figure}

Figure~\ref{fig:stellarfixed} shows the splitting for \(10M_\odot\)
and \(100M_\odot\) over \(250\leq\beta\leq2500\). Both rays bend by
less than \(1^\circ\) throughout this interval. Even the retrograde
deflection at \(\chi_{\rm BH}=1\) falls from \(1^\circ\) at \(\beta=233.15\)
to \(0.93149^\circ\) at \(\beta=250\) [Eq.~\eqref{eq:kerr-quad}].
At \(\beta=250\), the two masses correspond to \(b=3692\) and
\(36\,916\,\mathrm{km}\), respectively. For \(\chi_{\rm BH}=0.5\),
both give \(13.6157\) arcsec, including \(0.41472\) arcsec at one loop.

\paragraph{Comparison with Kerr geodesics.}
For \(m=10^6M_\odot\), \(\chi_{\rm BH}=0.5\) and \(\beta=250\),
the impact parameter is \(3.69156\times10^8\,\mathrm{km}\).
Using \((GM)_\odot^{\rm N}=1.3271244\times10^{20}\,\mathrm{m^3\,s^{-2}}\)
and \(G=6.67430\times10^{-11}\) in SI units, we obtain from
Eq.~\eqref{eq:astro-conversion}
\[
 g\simeq8.34681\times10^{87},\quad B\simeq2.08670\times10^{90},\quad
 w\simeq2.02100\times10^{-72},\quad \nu\simeq1.68689\times10^{16}.
\]
The four contributions in Eq.~\eqref{eq:astro-split-si} give
\begin{equation}
 (2D)_{\rm ret}\simeq\left(0.00366692989+0.00011520000
          +1.24416\times10^{-9}-4.86\times10^{-42}\right)^\circ
          \simeq0.003782131^\circ .
 \label{eq:astro-split-example}
\end{equation}
The Kerr geodesic integral gives \(0.003785027^\circ\)
[Eq.~\eqref{eq:kerr-benchmark-angles}]. The first two terms in
Eq.~\eqref{eq:astro-split-example} account for \(99.9234\%\) of this
splitting. Including all four leaves a deficit of \(0.0765\%\).
The Kerr expansion~\cite[Eq.~(19)]{IyerHansenWeak} gives
\begin{equation}
 (2D)_{\rm Kerr}=\frac{8\chi_{\rm BH}}{\beta^2}
   +\frac{20\pi\chi_{\rm BH}}{\beta^3}
   +\frac{384\chi_{\rm BH}+8\chi_{\rm BH}^3}{\beta^4}+O(\beta^{-5}).
 \label{eq:astro-kerr-expand}
\end{equation}
The \(\beta^{-4}\) term contributes \(2.83087\times10^{-6}\) degrees,
accounting for \(97.74\%\) of the discrepancy. The comparison does
not bound spin-odd terms beyond \(Q^2\).

\paragraph{Mean deflection.}
The bubble term in Eq.~\eqref{eq:finitemap} cancels in \(2D\) but
survives in the mean. The number of ways to choose \(k\) spinor indices
offsets the suppression by powers of \(w=\nu/g\). For fixed \(k\),
\(\binom{2s}{k}/g^k\) tends to \((2\chi_{\rm BH})^k/k!\), which
also bounds it from above since \(\binom{2s}{k}\leq(2s)^k/k!\).
At fixed \(\nu\), this bound allows us to take the limit term by term, giving
\begin{equation}
 E_{\rm bub}^{(\infty)}
 =\frac{32}{\pi\beta^5\nu^3}
  \sum_{\substack{k\geq5\\ k\ {\rm odd}}}
    f(k-1)\frac{(2\chi_{\rm BH}\nu)^k}{k!},\qquad
 E_{k=5}^{(\infty)}=-\frac{128\chi_{\rm BH}^5\nu^2}{45\pi\beta^5}.
 \label{eq:astro-bubble-limit}
\end{equation}
For \(m=10^6M_\odot\), we have \(s/B=0.002\) but
\(2sw=2\chi_{\rm BH}\nu\simeq1.69\times10^{16}\).
The \(k=5\) term alone gives a shift of
\(-8.24\times10^{18}\,\mathrm{rad}\), with all higher terms
in Eq.~\eqref{eq:astro-bubble-limit} having the same sign.
Although this large contribution renders the individual
deflection angles unreliable, it cancels in their difference,
which agrees with the Kerr geodesic result to within \(0.077\%\)
at the order retained here. The failure of the individual
deflections at astrophysical spins may be related to our
choice of setting the independent curvature-squared couplings
to zero. These couplings are not fixed by the Kerr three-point
multipoles. Cangemi et al.~\cite{Kerr2023} introduced additional
contact terms in their gravitational Compton amplitude to
ensure, among other conditions, a well-behaved large-spin limit.
Whether such interactions can remove the enhancement found
here remains an open question.

\section{Conclusions}
\label{sec:conclusions}

We have calculated the long-range one-loop amplitude for gravitational
scattering of a photon by a massive particle of arbitrary finite spin
\(s\) in the weak-field effective theory of gravity. We retained the
nonanalytic terms through order \(Q^2\) in the expansion at small
momentum transfer, where \(Q=\sqrt{-t}/m\). Taking half the trace
over the two photon polarizations gives the general expression in
Eq.~\eqref{eq:ch36-master}. For each \(s\), this expression applies
to any transition \(m_i\to m_f\) between magnetic substates of the
source and to any direction of incidence.

Describing the source by a chiral field allowed us to use the same
scalar master integrals for every spin. The spin dependence enters
through the interaction vertices and the external states. Before
taking the photon polarization trace, we checked the sum of the
thirteen covariant diagrams, including the gravitational ghost loop,
against the two-graviton and two-photon cuts. We performed this check
at \(w=0.01\) for all 21 spins \(s=0,\tfrac12,\ldots,10\).

In the spinless limit, the classical deflection extracted from the
elastic phase agrees with the Schwarzschild result through order
\(G^2\). The classical terms linear in the source spin reproduce Kerr
frame dragging. For equatorial rays, the difference between retrograde
and prograde deflection selects the terms odd under spin reversal.
The shift in their mean relative to a spinless source selects the
spin-dependent even terms. We obtained a finite sum for one such
contribution from the two-graviton bubble
[Eq.~\eqref{eq:finitemap}]. In our model it first appears at \(s=5/2\)
and reduces both bending angles equally. Other terms already shift
the mean at lower spin.

For inclined rays, different components of the angular momentum
contribute to the lateral deflection. At order \(G^2\) and to first
order in spin, the lateral phase gradient depends on the spin
component along the impact vector. Specifying the incoming direction
and impact vector introduces an additional classical term proportional
to the spin component along the beam~\cite{JKL}. This term survives
at axial incidence, where the radial deflections on opposite sides
of the source are equal.

For a spin-five source, we calculated the mean outgoing direction
of the photon conditional on the final spin projection of the source.
Including the interference between the tree and one-loop amplitudes,
we found that different final substates can give nearly equal radial
deflections and substantially different lateral deflections. Even
for transitions with the same change \(m_f-m_i\), the outgoing
direction depends on the initial substate.

The distinction between the splitting and the mean is particularly
important for sources of astrophysical mass. At fixed mass, angular
momentum, impact parameter and photon frequency, part of the
higher-spin bubble contribution survives the limit \(\hbar\to0\).
For the visible-light example of Sec.~\ref{sec:astro}, the large
value of \(2sw\) renders the expansion through \(Q^2\) unreliable
for the individual deflection angles. This contribution cancels
in their difference. At \(b=250r_g\) and \(\chi_{\rm BH}=0.5\),
the retained splitting agrees with the Kerr geodesic result to
within \(0.077\%\). Whether the independent curvature-squared
interactions omitted in our chiral action can suppress the large
common shift remains to be investigated.

Our calculation includes virtual corrections in the weak-field regime.
A comparison with measurements at finite energy resolution would
also require including unresolved soft-graviton emission in the
same observable.

Bohnenblust et al.\ used higher-spin Compton amplitudes to study
classical binary Kerr scattering at second post-Minkowskian
order~\cite{BinaryKerr}. A natural extension of our calculation is
to resolve the initial and final spin projections of both bodies.
Combining these transitions with the change in orbital motion would
allow us to follow the exchange of angular momentum between the two
spins and the orbit.

\appendix
\numberwithin{equation}{section}

\section{Physical spin states and operator matching}
\label{app:spin-derivation}

The source action contracts two chiral fields with the invariant
spinor pairing. In the normalized basis of Eq.~\eqref{eq:spin-project},
\(E_n=\epsilon^{\otimes n}|_{\mathrm{Sym}^n}\) pairs opposite spin
projections, with \((E_n)_{a_f a_i}=(-1)^{a_f}\delta_{a_f,n-a_i}\)
for \(\epsilon_{01}=1\). To recover the physical bra \(\xi_f^\dagger\)
at rest, we choose \(v_f=E_n^{-T}\xi_f^*\), so that
\(v_f^TE_n=\xi_f^\dagger\). Since \(B^T\epsilon B=\epsilon\) on
each index, \(U_s^TE_n=E_nU_s^{-1}\). Boosting the column gives
\begin{equation}
 \widetilde u_o=(U_s(p')v_f)^TE_n=\xi_f^\dagger U_s(p')^{-1}.
 \label{eq:appA-outgoing}
\end{equation}
Thus each factor \(M_j\) in Eq.~\eqref{eq:spin-project} becomes
\(B(p')^{-1}M_jB(p)\). We include both boosts before matching
the integrated coefficients in Eq.~\eqref{eq:chthree-allm}.

\paragraph{Operator matching.}
\label{app:spin-reduction}
\label{app:loop-derivation}
For a coefficient \(W\) averaged over photon helicities, let
\(D_k[W]\) denote the polynomial for one choice of \(k\) active
indices. Each spectator contributes \(A=1+yx\) in
Eq.~\eqref{eq:spin-project}. Summing over all choices gives
\begin{equation}
 \sum_{a_f,a_i=0}^n\sqrt{\binom n{a_f}\binom n{a_i}}
 \langle a_f|W|a_i\rangle y^{a_f}x^{a_i}
 =\sum_{k=0}^n\binom nk A^{n-k}D_k[W].
 \label{eq:appB-count}
\end{equation}
A curvature insertion fixes two indices. The weights in
Eq.~\eqref{eq:source-action} recover the same multiplicity,
\(\sum_{d=k-2}^{n-2}(n-d-1)\binom d{k-2}=\binom nk\).
\par
To generate the polynomials for all symmetrized products of
\(X,S_z,Y\) at once, we define
\begin{equation}
 F=(1,y)\left[\exp\!\left(
 \frac{\lambda_x\sigma_x+\lambda_z\sigma_z-\lambda_y\sigma_y}{2}
 \right)-I_2\right]\begin{pmatrix}1\\x\end{pmatrix}.
 \label{eq:appB-generator}
\end{equation}
Since generators on distinct indices commute, the polynomial on
\(n\) indices is \((A+F)^n\). We match \(D_k[W]\) to derivatives
of \(F^k\) at \(\boldsymbol\lambda=0\), which weight all orderings
equally. Equating coefficients of \(y^px^q\) for \(0\le p,q\le k\le4\) gives
\(\sum_{k=0}^4(k+1)^2=55\) equations of rank 35. For each branch
and power of the transfer, we determine the \(\binom73=35\)
coefficients and check the remaining 20 equations. Only seven
operators contribute.
\paragraph{The \(Q^0L\) coefficient.}
To see how the external boosts generate a quadratic spin term,
consider the box contribution \(64i\pi w^3(A-QT/2)^n/Q^2\), where
\(T=(1+x)(1-y)\). In the Breit frame,
\(U_s(p)=U_s(p')^{-1}=e^{\zeta S_z}\) with \(\sinh\zeta=Q/2\).
The boosts multiply \(y^{a_f}x^{a_i}\) by \(e^{(n-a_f-a_i)\zeta}\).
For one index this gives
\begin{equation}
 e^\zeta\left.\left(A-\frac Q2T\right)\right|_{(x,y)\to e^{-\zeta}(x,y)}
 =A-\frac Q2(x-y)-\frac{Q^2}{8}A+O(Q^3).
 \label{eq:appB-boost}
\end{equation}
This polynomial represents \(e^{-iQ\sigma_y/2}\) through order
\(Q^2\). Its symmetric product gives \(I+iQY-Q^2Y^2/2\), so the
\(1/Q^2\) pole contributes \(-32i\pi w^3Y^2\) to \(\overline B_0\).
For \(s=1\), the transition \(-1\to+1\) selects \([y^0x^2]\) in
Eq.~\eqref{eq:spin-project}. Both indices must flip, so
\((Y^2)_{+1,-1}=-\langle 1,+1|S_+^2|1,-1\rangle/4=-1/2\).

\section{Angular integration of the two-graviton bubble at higher spin}
\label{app:bubble-derivation}

We derive the weight \(f(k-1)\) in Eq.~\eqref{eq:Fn} for a given
choice of \(k\ge5\) spinor indices. In the rest frame of timelike
\(q\), the two on-shell gravitons have energy \(\sqrt t/2\) and propagate
in opposite directions \(\pm(x,y,v)\). Here \(v\) is the direction
cosine with respect to the photon axis. We define \(A=v-ix\) and factor \(\kappa^2m^2\)
out of each tree in Eq.~\eqref{eq:doublecut}. For either assignment
of opposite helicities \(\lambda=\pm1\), the photon propagators give
\(1/(1+v)+1/(1-v)=2/(1-v^2)\) up to a common factor. The leading
photon trace is
\begin{equation}
 \overline{\mathcal T}_\gamma\sim\frac{Q^2 W_\lambda}{1-v^2},
 \qquad W_\lambda=-\frac{F_\lambda^2[F_\lambda^2+2A^2(y-\lambda)^2]}{16A^4},
 \qquad F_\lambda=vA-1+\lambda y .
 \label{eq:photon-weight}
\end{equation}
We evaluate the source tree in a fully polarized state pointing along
\((n_1,n_2,z)\) in the Breit basis
\((\hat{\boldsymbol t},\hat{\boldsymbol v},\hat{\boldsymbol u})\)
of Eq.~\eqref{eq:ch36-directions}. We set \(m=1\).
The graviton with vanishing chiral curvature carries momentum \(l_+\).
The two vertex orderings give internal momenta \(p'-l_+\) and
\(p+l_+\).

Let \(d\) denote the inverse source propagator and \(D\) the
expectation value of \(D_{uv}-I_2\) in Eq.~\eqref{eq:derivative-pair}
on one spinor at the curvature vertex. Here \(\delta\) denotes
its value at \((p',p)\). For a common null polarization \(c\)
transverse to both cut momenta, \(C\) is the expectation value of
\(D_{uv}\) with the internal momentum replaced by \(c/(2p\cdot c)\).

The three-graviton current vanishes in this gauge. For \(h=k-4\ge1\),
let \(J=D-\delta-dC\). At generic angles, the common curvature and
polarization factor \(\mathcal N\) scales as \(Q^{-2}\). To obtain the
leading source amplitude, we therefore expand the remaining factor
through second order in \(\delta\) and \(J\), both of which are \(O(Q)\).
For each ordering, the exchange, vierbein and connection terms in
Eq.~\eqref{eq:source-action} combine to give
\[
 -\frac{D^{h+2}}{d}+(h+2)C\delta^{h+1}
 +[2C(D-\delta)-dC^2]\sum_{j=0}^h(j+1)\delta^jD^{h-j}
 =-\frac{D^hJ^2}{d}+O(Q^3).
\]
The sum runs over the possible positions of the spin connection.
For \(k=5\), the vierbein term cancels the remaining term proportional
to \(\delta^2\). Writing \(U=2wA\), we find to leading order that
\(J=Q(n_1+i n_2)/2\) and
\(\mathcal N=U^4(n_1-i n_2)^2/(16Q^2)\). Labeling the two orderings
by \(\tau=\pm1\), we have \(d_\tau=\tau\lambda U\) and
\(D_\tau=\lambda U(\tau-z)/2\). Restoring the common factor and
summing both orderings gives, for each choice of \(k\) indices,
\[
 -\frac{U^4(1-z^2)^2}{64}\sum_{\tau=\pm1}\frac{D_\tau^h}{d_\tau}
 =\frac{(-\lambda)^{k-5}U^{k-1}}{2^{k+2}}\mathcal P_k(z),
 \qquad \mathcal P_k(z)=(1-z^2)^2[(z-1)^h-(z+1)^h].
\]
The source factor \(A^{k-1}\) cancels the denominator \(A^4\) in
Eq.~\eqref{eq:photon-weight}. Reflection \(y\to-y\) interchanges
\(W_+\) and \(W_-\), so the helicity sum integrates to zero for
even \(k\). Multiplying the bubble normalization
\(-(\kappa^2m^2)^2/(32\pi^2g^2)=-32\) by \(2^{k-1}/2^{k+2}\) gives
the factor \(-4\) in Eq.~\eqref{eq:Fn}.

For odd \(k\), let \(r=k-1\). Using \(y^2=1+A^2-2Av\), we expand
the numerator as a polynomial. The azimuthal average of each power
is a Legendre polynomial, \(\langle A^\ell\rangle=P_\ell(v)\). This gives
\begin{equation}
 G(A,v)=A^4(W_++W_-)=\sum_{j=0}^6g_j(v)A^j,\quad
 N_r(v)=\langle A^{r-4}G\rangle=\sum_{j=0}^6g_j(v)P_{r-4+j}(v).
\end{equation}
At \(v=\pm1\), \(A=v\) and \(y=0\), so \(F_\lambda=0\).
The photon poles cancel, and the regular \(Q^2\) cut gives only
\(Q^2L\) by Eq.~\eqref{spin3-four-masters}.

Since \(N_r\) is even, we may integrate with \(1/(1-v)\) in place of
\(1/(1-v^2)\). The bound \(\deg g_j\le j\) makes
\([g_j(v)-g_j(1)]/(1-v)\) orthogonal to \(P_{r-4+j}\).
The endpoint coefficients satisfy
\mbox{\(G(\tau,1)=-[(1-\tau)^6+(1-\tau)^2]/2\)} and \(\sum_j g_j(1)=0\),
so we may subtract unity from each Legendre polynomial. The identity
\[
 \frac12\int_{-1}^1\frac{P_\ell(v)-1}{1-v}\,dv
 =-\sum_{a=1}^{\ell}\frac1a
 =\int_0^1\frac{\tau^\ell-1}{1-\tau}\,d\tau ,
\]
then reduces the angular integral to
\begin{equation}
 f(r)=\frac12\int_{-1}^1\frac{N_r(v)}{1-v^2}\,dv
 =-\frac12\int_0^1\tau^{r-4}\big[(1-\tau)^5+(1-\tau)\big]\,d\tau .
 \label{eq:appC-beta}
\end{equation}
The beta integrals give Eq.~\eqref{fkdefinition}. In the beam basis,
a spinor \((1,\zeta_0)^T\) has longitudinal polarization
\(z=(1-\zeta)/(1+\zeta)\) with \(\zeta=|\zeta_0|^2\). Hence
\[
 (1+\zeta)^n\mathcal P_k(z)
 =-2^k(1+\zeta)^{n-k}(\zeta^2+\zeta^{k-2}).
\]
The spinor coordinate and its conjugate occur with equal powers,
so the bubble is diagonal in this basis. Dividing the coefficient
of \(\zeta^j\) by \(\binom nj\) gives Eq.~\eqref{eq:ch36-bubble}.

\section{Transverse transform and Kerr deflection}
\label{app:angle-derivation}

\paragraph{Fourier kernel.}
At fixed azimuth \(\phi_b\), we integrate over the transfer
azimuth \(\varphi\) and then the radial variable \(x=q_\perp b\).
For \(\ell=|h|\), the two integrals are
\begin{equation}
\begin{aligned}
 \int_0^{2\pi}\frac{d\varphi}{2\pi}\,
 e^{-ix\cos(\varphi-\phi_b)+ih\varphi}
 &=(-i)^\ell e^{ih\phi_b}J_\ell(x),\\
 \int_0^\infty dx\,x^{1+2\nu}J_\ell(x)
 &=2^{1+2\nu}\frac{\Gamma(1+\ell/2+\nu)}{\Gamma(\ell/2-\nu)} .
\end{aligned}
\label{app:angle-kernel}
\end{equation}
The radial integral converges for
\(-1-\ell/2<\operatorname{Re}\nu<-1/4\).
Restoring \((mb)^{-2\nu}/(2\pi b^2)\) and analytically continuing
in \(\nu\) gives \(K_h\) in Eq.~\eqref{eq:ch4-hankel}.

\paragraph{Spin dipole.}
The term \(40i\pi^2 w^2 v_1\) in Eq.~\eqref{eq:ch36-master} contributes
at long range because it depends on the transfer direction even at
order \(Q^0\).
In an elastic state, \(v_1=\mathbf A\cdot\mathbf q_\perp/q_\perp\)
with \(\mathbf A=\langle\mathbf S\rangle\times\hat{\mathbf k}\).
Since \(i\mathbf q_\perp\) transforms to \(-\nabla_{\mathbf b}\),
the dipole phase is
\begin{equation}
 \Phi_{\rm dip}^{(1)}
 =-10\pi^2G^2m\omega\,\mathbf A\cdot\nabla_{\mathbf b}\frac1{2\pi b}
 =\frac{5\pi G^2m\omega}{b^2}
 \langle\mathbf S\rangle\cdot\hat{\mathbf e}_\phi .
\end{equation}
Using \(\partial_{\phi_b}\hat{\mathbf e}_\phi=-\hat{\mathbf b}\)
in Eq.~\eqref{eq:anglemap} gives the radial and lateral terms
\(10\pi J_h\) and \(-5\pi J_b\) in Eq.~\eqref{eq:fixed-dipole}.
The \(J_n\) term comes from Eq.~\eqref{eq:mixed-brackets}.

\paragraph{Kerr geodesics.}\label{app:kerr-quadrature}

In units of \(r_g\), set \(a=\chi_{\rm BH}\), \(u=1/r\) and
let \(\ell=L_Z/E_\gamma=\pm\beta\) be the signed impact parameter,
positive for prograde motion. The first positive root \(u_0\) of
\(F\) marks the turning point in the equatorial deflection
integral~\cite{KerrGeodesic},
\begin{equation}
\begin{aligned}
 F(u)&=1-(\ell^2-a^2)u^2+2(\ell-a)^2u^3,\\
 \theta(\ell)&=2\left|\int_0^{u_0}
 \frac{\ell-2(\ell-a)u}{(1-2u+a^2u^2)\sqrt{F(u)}}\,du\right|-\pi .
\end{aligned}
\label{eq:kerr-quad}
\end{equation}
The substitution \(u=u_0(1-v^2)\) removes the endpoint singularity.
For \(a=1\), integration gives \(\theta(-233.14557)\simeq1^\circ\).
For \(a=1/2\), the retrograde and prograde deflections differ by
\begin{equation}
 \theta(-250)-\theta(+250)
 \simeq0.9295878591^\circ-0.9258028317^\circ
 \simeq0.0037850274^\circ .
 \label{eq:kerr-benchmark-angles}
\end{equation}

\section{A four-unit transition for a spin-five source}
\label{app:spin5-angles}

We illustrate the calculation of the conditional mean angles in
Fig.~\ref{fig:s5-final-states}(a) and (c) for the transition
\(m_i=0\to m_f=+4\). We take \(s=5\), \(g=10,\ w=0.01,\ B=10^5,\ \eta=\psi=0,\ \phi_b=30^\circ\)
and \(\iota=45^\circ\). Each spin generator changes the projection by
at most one unit. Only two terms in Eq.~\eqref{eq:ch36-master} can
therefore contribute,
\begin{equation}
 \left.\frac{\mathcal A^{(1)}_{4,0}}{g^2}\right|_{\rm transfer}
 =Q^2L\left(\frac{8i\pi}{3}w^3v_4+\mathcal U_{4,0}\right),
 \qquad v_4=72\sqrt{70}\left(\frac{-\sin\iota\cos\varphi+i\sin\varphi}{2}\right)^4 .
 \label{eq:s504-reduced}
\end{equation}
All four factors in \(v_4\) must raise the projection.
The down-spin counts \(a_f=1,\ a_i=5\) select \([yx^5]\) in
Eq.~\eqref{eq:ch36-weights}. For \(\mathcal U_{4,0}\), summing
over \(k=5,7,9\) in Eq.~\eqref{eq:ch36-bubble} gives
\begin{equation}
 \mathcal U_{4,0}=\sqrt{70}\left(-\frac{12}{5}w^4-\frac{30}{49}w^6
                          +\frac{43}{1080}w^8\right).
 \label{eq:s504-bubble}
\end{equation}
For \(\Delta m_Z=4\), the outgoing packet starts with the tree
amplitude. Since the dipole and quadrupole matrix elements vanish,
we use the full long-range tree pole,
\begin{equation}
 \mathcal M^{(0)}_{\rm pole}
 =\frac{32\pi gw^2}{Q^2}\sum_{p=0}^{10}\frac{(iQ S_v)^p}{p!}
 \otimes\mathbf 1_\gamma .
 \label{eq:s504-treepole}
\end{equation}
On the pole \(q_1=\pm i q_2\), in the transverse basis, the
single-index generator is nilpotent. The ten factors in Eq.~\eqref{eq:tree-sewn}
therefore give a polynomial ending at \(p=10\). Only powers \(p\ge4\)
connect these states. Mixed harmonics contain \(q_1^2+q_2^2\),
which cancels the pole, leaving contact terms at the origin,
outside the packet. We transform \(h=\pm p\) at tree level and
\(h=0,\pm2,\pm4\) at one loop using Eqs.~\eqref{eq:ch4-transform}
and~\eqref{eq:ch4-hankel}. At the packet center, the tree and
photon-averaged loop amplitudes \(T(\mathbf x),V(\mathbf x)\) are
\[
 T(\mathbf b)=(-0.800135-1.383384i)\,10^{-19},\qquad
 V(\mathbf b)=(-5.860681+3.325703i)\,10^{-19}.
\]

We use the real envelope \(W=[1-|\mathbf x-\mathbf b|^2/(0.1b)^2]_+^3\),
where \([z]_+=\max(z,0)\). Let \(\langle\cdot\rangle_W\) denote the
normalized average with weight \(W^2\). We define the derivatives
\(\mathcal D_a=b\hat{\mathbf e}_a\cdot\nabla_{\mathbf x}\) along
\(\hat{\mathbf e}_{\rm rad}=-\hat{\mathbf b}\) and
\(\hat{\mathbf e}_{\rm side}=\hat{\mathbf k}\times\hat{\mathbf b}\).
The corresponding momentum operator is \(-i\mathcal D_a/b\).

The real envelope carries no current. Since the tree amplitude
is proportional to the photon identity, only the photon trace \(V\)
enters the interference. The tree and interference contributions
to the channel weight \(N\) and dimensionless current \(J_a\) are
\begin{equation}
 \begin{aligned}
 N_0&=\langle|T|^2\rangle_W,&
 N_1&=2\operatorname{Re}\langle T^*V\rangle_W,\\
 J_{0a}&=\operatorname{Im}\langle T^*\mathcal D_aT\rangle_W,&
 J_{1a}&=\operatorname{Im}\langle T^*\mathcal D_aV+V^*\mathcal D_aT\rangle_W .
 \end{aligned}
 \label{eq:s504-current}
\end{equation}
The tree contributions \(N_0,J_{0a}\) are \(O(G^2)\) and the
interference terms are \(O(G^3)\). We can therefore determine
the angle through \(O(G)\). At \(O(G^2)\) we would also need the
squared one-loop amplitude and the interference between the tree
and two-loop amplitudes.
Expanding the normalized current gives
\begin{equation}
 \Theta_a=\frac{1}{wB}
 \left(\frac{J_{0a}}{N_0}+\frac{J_{1a}}{N_0}
                  -\frac{J_{0a}N_1}{N_0^2}\right).
 \label{eq:s504-angle}
\end{equation}
Using 32 Gauss--Legendre nodes in the squared radius and 128
azimuthal points, we find \(N_1/N_0=0.0693420960\). The table
lists the contribution of each term in Eq.~\eqref{eq:s504-angle}.
\begin{center}
\begin{tabular}{lrr}
\toprule
Contribution & Radial (arcsec) & Lateral (arcsec)\\
\midrule
Tree level & $-0.005868$ & $-829.930709$\\
Tree--loop interference in the numerator & $+82.920544$ & $-45.290181$\\
Change in normalization & $+0.000407$ & $+57.549135$\\
\midrule
Total through interference order & $+82.915083$ & $-817.671755$\\
\bottomrule
\end{tabular}
\end{center}
Doubling both quadrature orders leaves the displayed angles unchanged.
The tree harmonic \(h=-4\) dominates the lateral angle. At the packet
center, \(V/T\simeq0.0347-4.2164i\). Only \(\operatorname{Re}(T^*V)\)
enters \(N_1\), so the small ratio \(N_1/N_0\) places no bound on
higher-order corrections.

\clearpage

\section{Spinless limit and comparison with earlier calculations}
\label{app:literature-comparison}

Setting \(s=0\) in Eq.~\eqref{eq:ch36-master} removes all spin
moments and \(\mathcal U_0\). Only the azimuthally symmetric
harmonic \(h=0\) remains, so the deflection is radial for every
orientation. With \(R=\ln(2w)\) and \(B=mb\), Eq.~\eqref{eq:anglemap}
gives
\begin{equation}
\begin{aligned}
 \theta_0={}&\frac{4g}{B}+\frac{15\pi g^2}{4B^2}
 +\frac{g^2}{\pi B^3}\left(64H_b+48R-\frac{352}{15}\right)
 -\frac{15\pi g^2}{32 B^4w^2}(21w^2-12w+2)\\
 &+\frac{4g^2}{\pi B^5w^2}
 \left[(48w-16)R+32w^2+\frac{488w+214}{15}+(5-4H_b)(2-16w)\right].
\end{aligned}
\label{eq:F-radial}
\end{equation}
At \(g=10,\ w=0.01,\ b=10^4r_g\), all \(2220\) sampled orientations
give \(82.50592250''\) at tree level and \(0.02430340''\) at one loop.

\paragraph{Scalar amplitudes.}
For \(Q\ll w\ll1\), we take the tree pole to be positive
and align the helicity phases in the forward limit. We write
\(\operatorname{Re}\mathcal A^{(1)}_{00}/(g^2w^2)\supset
30\pi^2/Q+dL^2+eL\).
The logarithms contribute \(G^2m C_0/(\pi b^3)\) to the angle,
where \(C_0=d(2H_b-1)-e/2\). The first two rows give the published
amplitude expansions and the last gives our scalar limit in the
same conventions.
\begin{center}
\begin{tabular}{@{}lcc@{}}
\toprule
Input & \(d\) & \(e\)\\
\midrule
Bai and Huang~\cite[Eq.~(3.19)]{BaiHuang} & \(-32\)& \(224/15\)\\
Ma and Zeng~\cite[Eq.~(2.42)]{MaZeng} & \(32\)& \(212/3\)\\
Our scalar limit & \(32\) & \(-96R-256/15\)\\
\bottomrule
\end{tabular}
\end{center}
To trace the differences back to the loop integrals, we re-expand
Bai and Huang's integral coefficients and independently reduce the
diagrams in Ma and Zeng's gauge. Both calculations reproduce the
last row. With \(W=p\cdot k\), the bubble, massless and massive
triangles, and direct and crossed boxes enter in the combination
\begin{equation}
 \frac{\mathcal A^{(1)}_{00}}{\kappa^4 W^2}\supset
 \frac{113}{480}J_2+tJ_{3,0}-\frac{15}{16}m^2J_{3,m}
 +W^2J_{4,s}+(W^2+2Wt)J_{4,u}.
 \label{eq:F-five}
\end{equation}
The massless triangle contributes \(+L^2/2\) to \(16\pi^2tJ_{3,0}\).
The \(1/t\) pole of the crossed box makes the term \(2Wt\) in its
coefficient relevant at this order. Together the two boxes
contribute \(-96R-32\) to \(e\).

\paragraph{Radial logarithms at linear order in spin.}
The mixed term in Eq.~\eqref{eq:mixed-brackets} affects only the
lateral angle. For the radial angle, we compare Kim's helicity
average~\cite{Kim} with the two-graviton contribution to our phase.
We define
\(S_\perp=\langle\mathbf S\rangle\cdot(\hat{\mathbf k}\times\hat{\mathbf b})\)
and write \(\theta_{\log}=G^2(mC_0+S_\perp C_1/b)/(\pi b^3)\).

We use the integral coefficients in
\emph{integralcoeffs.m} (arXiv:2207.04970v3). Relative to Kim's
displayed phase, re-expansion shifts \(C_0\) by \(48R+16\) and \(C_1\) by
\(144R+48\). The reconstructed coefficients agree with our \(hh\)
cut at the orders shown. Adding the \(\gamma\gamma\) cut gives
the full coefficients in the last row.
\begin{center}
\begin{tabular}{@{}lcc@{}}
\toprule
Input & \(C_0\) & \(C_1\)\\
\midrule
Kim, displayed phase & \(48H_b-746/15\) & \(144H_b-1226/5\)\\
Reconstructed Kim and our \(hh\) cut & \(48(H_b+R)-506/15\) & \(144(H_b+R)-986/5\)\\
Our \(\gamma\gamma\) cut & \(16H_b+154/15\) & \(48H_b+74/5\)\\
\midrule
Sum of both cuts & \(64H_b+48R-352/15\) & \(192H_b+144R-912/5\)\\
\bottomrule
\end{tabular}
\end{center}
The sum reproduces Eqs.~\eqref{eq:F-radial} and~\eqref{eq:astroodd}
at the indicated orders. The difference between the two \(hh\)
amplitudes still contains a term proportional to \(v_1\). In units
of \(g^2\), its coefficient is \(16\pi w^3 QL/3-10i\pi^2w^2Q^2/3\).
The first term gives a purely imaginary elastic phase, and the second
contributes at higher order in \(1/b\).

\clearpage
\begingroup
\raggedright

\endgroup
\end{document}